\documentclass[sigconf]{acmart}
\AtBeginDocument{%
  }

\copyrightyear{2027}
\acmYear{2027}
\setcopyright{cc}
\setcctype{by}
\acmConference[IUI '27]{32nd International Conference on Intelligent User Interfaces}{February 08--11, 2027}{Helsinki, Finland}
\acmBooktitle{32nd International Conference on Intelligent User Interfaces (IUI '27), February 08--11, 2027, Helsinki, Finland}
\acmDOI{10.1145/3817122.3872901}
\acmISBN{979-8-4007-2765-8/2027/02}

\usepackage{array}
\usepackage{graphicx}
\usepackage{float}
\usepackage{booktabs}
\usepackage{tabularx}
\usepackage{colortbl}
\usepackage{enumitem}
\usepackage{xspace}
\newcommand{\system}{\textsc{Explorative AD}\xspace}

\usepackage{multirow}
\usepackage{hyperref}
\usepackage{xcolor}

\definecolor{RevisionBlue}{RGB}{0,70,180}

\newif\ifshowchanges
\showchangesfalse % Change this one line to \showchangesfalse for the clean PDF.
\newif\ifshowdeletedtext
\showdeletedtextfalse % Optional: true displays the deleted wording in brackets.

\DeclareRobustCommand{\rev}[1]{%
  \ifshowchanges{\color{RevisionBlue}#1}\else#1\fi}
\DeclareRobustCommand{\revdelete}[1]{%
  \ifshowchanges
    {\color{RevisionBlue}%
      \ifshowdeletedtext
        [Deleted: #1]%
      \else
        [deleted]%
      \fi}%
  \fi}

\begin{document}


\title[Explorative AD: Toward Conversational AD for a 360° VR Musical Experience with Blind and Low-Vision Viewers]
{Explorative AD: Toward Conversational Audio Description for a 360° VR Musical Experience with Blind and Low-Vision Viewers}


\author{Khang Dang}
%\authornote{Contributions}
\email{khang.dang@rutgers.edu}
\orcid{0000-0003-3481-497X}
\affiliation{%
  \institution{New Jersey Institute of Technology}
  \city{Newark}
  \state{New Jersey}
  \country{USA}
}
\affiliation{%
  \institution{Rutgers University}
  \city{New Brunswick}
  \state{New Jersey}
  \country{USA}
}

\author{Prajwal Shah}
%\authornote{Contributions}
\email{ps2249@njit.edu}
\orcid{0009-0000-3704-2421}
\affiliation{%
  \institution{New Jersey Institute of Technology}
  \city{Newark}
  \state{New Jersey}
  \country{USA}
}

\author{Sooyeon Lee}
\email{sooyeon.lee@njit.edu}
\orcid{0000-0002-4971-2004}
\affiliation{%
  \institution{New Jersey Institute of Technology}
  \city{Newark}
  \state{New Jersey}
  \country{USA}
}

%%\renewcommand{\shortauthors}{Trovato et al.}

\begin{abstract}
Production audio description (AD) provides access to visual information but cannot anticipate every detail that blind and low-vision (BLV) viewers may want to know. This challenge is particularly pronounced in 360° virtual reality (VR) musical performances, where actions unfold around viewers and narration must fit around dialogue, lyrics, and music. We present Explorative AD, a conversational interface that complements production AD by allowing viewers to pause playback, ask spoken questions, receive personalized descriptions, and explore different viewing directions before resuming. The system combines each question with conversation history and a current head-aligned image. In a study with 15 BLV adults, participants first watched a 360° VR musical excerpt with production AD and then repeated it with Explorative AD. Across 54 pauses, we analyzed 111 questions: 84 (75.7\%) were outside the scene-overview category, and 60 (54.1\%) depended on earlier conversation or playback context. Of 57 within-pause follow-ups, 41 (71.9\%) sought new or additional information. Although only 49 questions (44.1\%) were answered correctly through the complete speech-to-answer pipeline, 31 of these successful questions concerned specific details outside the overview category and 26 depended on earlier context. Fourteen participants (93.3\%) valued asking questions, and participants reported greater ability to picture performers' actions and understand events after the augmented repeat viewing. Our findings characterize what viewers want to know beyond production AD and the evidence required to answer their questions. We derive design requirements for future conversational AD systems to maintain relevant referents, retrieve appropriate evidence across viewpoints and playback time, distinguish current from outdated scene information, support clarification and repair, and preserve viewer control while helping viewers discover opportunities for exploration.
\end{abstract}



\begin{teaserfigure}
  \centering
  \includegraphics[width=\textwidth, keepaspectratio]{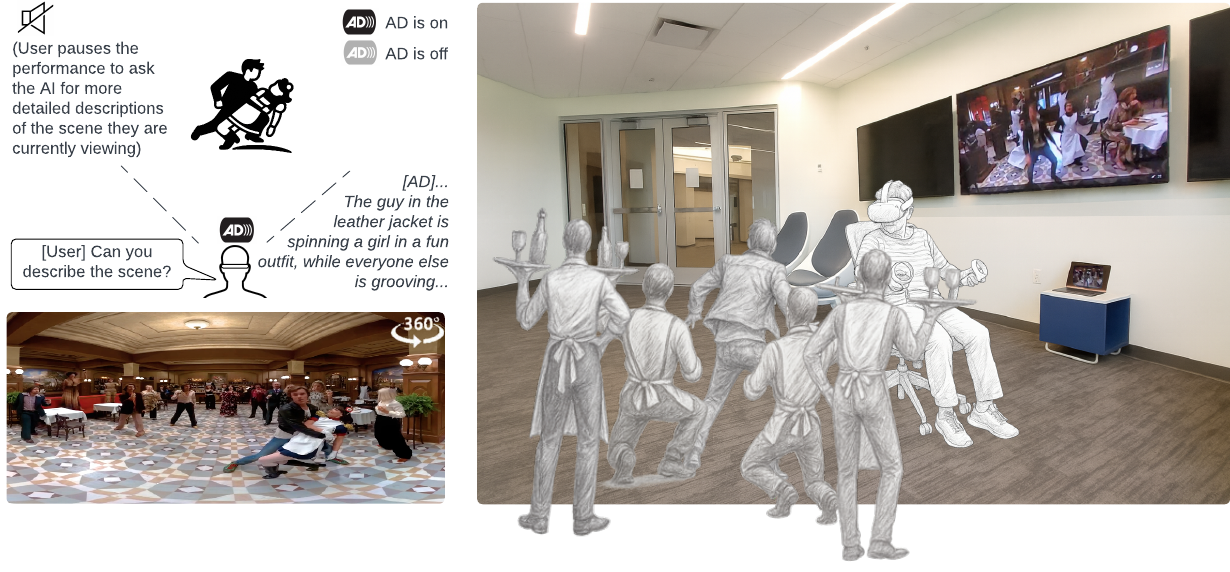}
  \caption{With \system, a participant pauses the musical, asks about the scene currently in view, hears a generated description, and can ask follow-up questions before resuming. The headset view is mirrored for researcher monitoring.}
  \Description{A conceptual illustration and laboratory photograph demonstrate conversational audio description in 360-degree VR. On the left, a viewer pauses a musical performance and asks, “Can you describe the scene?” An illustrative AI response describes a man in a leather jacket spinning his dance partner while others dance. Below, a panoramic image shows performers dancing in a restaurant. On the right, illustrated performers surround a seated headset wearer within a laboratory photograph, representing the immersive experience. A wall-mounted display shows the musical scene visible through the headset.}
  \label{fig:teaser}
\end{teaserfigure}


\maketitle

\section{Introduction}
\label{sec:introduction}

\rev{Audio description (AD) conveys visual information, including people, actions, settings, spatial relationships, and scene changes, to blind and low-vision (BLV) viewers \cite{benecke2004audio,remael2015pictures}. In immersive media, it can help viewers form a mental model of their surroundings, follow action, and decide what to investigate. For prerecorded media, AD is typically authored in advance and inserted into gaps between dialogue, lyrics, music, and other meaningful sounds; we call this \emph{production AD}. This timing constraint is especially severe in musical theater, where choreography and staging continue while few gaps remain for description \cite{castle2022musical,snyder2022opera,dang2024towards}. In 360° video, viewers also choose where to look, so production AD cannot anticipate every relevant detail or viewpoint. Earlier interviews with BLV audiences identified requests for adjustable AD and AI-assisted questions about specific visual details \cite{dang2023opportunities}.}

\rev{Conversational AD lets viewers choose which additional information to request and when. They can pause, ask about the scene, follow up or turn toward another view, and then resume without placing generated speech over dialogue or lyrics. Production AD provides a shared account of the performance, while inquiry adds details relevant to an individual's interests. However, we know little about what BLV viewers would ask beyond production AD in a changing 360° virtual reality (VR) musical. These needs arise during interaction and cannot be fully anticipated through predefined preferences. A general scene description may leave questions about dancers, costumes, choreography, spatial relationships, or something mentioned earlier.}

\rev{We use \emph{evidence needs} to describe the dialogue and visual sources required to interpret and answer a question. A request may refer to an earlier exchange, someone in another view, or an event unfolding over a playback interval. The current question and captured view may therefore be insufficient, even when dialogue history is retained. Observing naturally arising questions and evaluating the answers can reveal both the information viewers want and the evidence a conversational AD system needs to provide it.}

\rev{We present \system (Figure~\ref{fig:teaser}), a pause--ask--resume interface for inquiry during a 360° VR musical. It combines the transcribed request with conversation history and a newly captured head-aligned view. Participants select and approve delivery preferences so that generated descriptions use their preferred voice and style. Viewers can ask additional questions or explore another part of the scene before resuming, retaining control over the timing and depth of inquiry. We ask three research questions:}

\begin{description}[leftmargin=0.7cm,labelindent=0cm,style=nextline]
  \item[\textbf{RQ1: Information needs and interaction.}] What visual information did BLV participants seek beyond production AD during a 360° VR musical, and how did they use pauses, head turns, and questions to obtain it?
  \item[\textbf{RQ2: Evidence needs and answer quality.}] How well did the speech-to-answer pipeline address participants' information needs, and what evidence needs and answer failures emerged as their questions developed across dialogue, viewpoint, and playback time?
  \item[\textbf{RQ3: Experience and design implications.}] How did BLV participants experience personalized inquiry as an addition to production AD for a 360° VR musical, and what requirements for future interactive AD systems emerged from their experiences and feedback?
\end{description}

We studied 15 BLV adults using one 360° VR musical excerpt. To focus on what viewers still wanted \emph{beyond} production AD, participants first experienced the production AD track and then repeated the excerpt with the same track plus \system. The questions we analyze therefore reflect details participants chose to seek after receiving authored AD.

We contribute (1) an empirical characterization of multi-turn, participant-driven inquiry beyond production AD, based on 111 questions across 54 self-selected pauses, showing what BLV viewers chose to ask and how their information needs developed during interaction; (2) an empirical account of the evidence needs of conversational AD, showing when dialogue history and a current head-aligned view supported an answer and when participants' inquiries required an earlier referent, another viewing direction, or a different playback moment; and (3) design requirements derived from the observed inquiry patterns and system failures: maintaining relevant referents, retrieving evidence suited to each question, distinguishing current from outdated scene information, supporting simple clarification or retry when answers are unsatisfactory, and preserving personalized inquiry as a complement to production AD. The Discussion illustrates how future systems could implement these requirements.

\section{Related Work}
\label{sec:relatedwork}

\subsection{Audio Description Selectivity and Individual Information Needs}

Because AD must coexist with the original soundtrack, it is necessarily selective: describers decide what visual information to include, when to speak, and how to phrase descriptions \cite{benecke2004audio,remael2015pictures,vercauteren2014translational}. These decisions become especially difficult for theater, dance, and music, where narration must coexist with dialogue, lyrics, music, and other meaningful sounds while performers, staging, costumes, and choreography continue to change \cite{di2018audio,cavallo2015seeing,patiniotaki2022audio,castle2022musical,castle2022attending,snyder2022opera}. Production AD can therefore provide a carefully authored account of a performance, but it cannot describe every visual detail that may become relevant to an individual viewer.

Prior work also shows that viewers differ in what they want AD to emphasize and how they prefer descriptions to be delivered. These preferences vary by visual experience, genre, purpose, prior knowledge, and listening context \cite{jiang2024s,chmiel2022homogenous,lopez2018audio,kreiss2022context,natalie2024audio}. Recent systems have explored user controls for voice, speed, detail, interaction style, and modality \cite{jiang2025audio,ma2026same,mishra2025tactalk}. Such personalization can shape how descriptions are selected or delivered, but predefined preferences cannot anticipate every question that may arise about a particular person, action, object, moment, or part of a scene.

Together, prior work suggests two complementary forms of adaptation. Authored AD selects visual information in advance, while preference-based personalization can adjust what descriptions emphasize or how they are delivered. Neither, however, allows viewers to specify an unforeseen information need that arises at a particular moment during viewing. Participant-driven inquiry addresses this remaining gap by allowing the viewer to decide not only how information is presented, but what information is requested. The next subsection situates this form of viewer-initiated inquiry within interactive video-access systems.

\subsection{Interactive Video Access and Viewer-Initiated Inquiry}

Interactive video-access systems increasingly move beyond a single fixed description by allowing BLV users or content creators to inspect, modify, navigate, or request visual information \cite{wang2021toward,yuksel2020human,pavel2020rescribe,huh2023avscript,li2025videoa11y,cheema2025describepro,li2026adcanvas}. Creator-facing systems such as DescribePro and ADCanvas establish important precedent for conversational AD authoring and VQA \cite{cheema2025describepro,li2026adcanvas}. Our focus differs in examining viewer-initiated inquiry during consumption of a continuously unfolding performance.

Several viewer-facing systems provide important foundations for this interaction model. SPICA augments existing AD with temporal navigation and spatial exploration of objects in keyframes \cite{ning2024spica}. Describe Now lets BLV viewers request concise or detailed AI descriptions at a self-selected playback time \cite{cheema2025describe}. ViDscribe combines customizable AI-generated AD with a conversational VQA interface for online videos \cite{cheema2026vidscribe}. Branch Explorer makes 360° video interactive through branching narratives and immersive audio guidance \cite{xu2025branch}. Our earlier conversational AD demo combined head-aligned images, speech input, dialogue history, and personalized narration in 360° VR \cite{dang2025personalized}, but did not report an empirical evaluation of participants' inquiry or answer quality. Table~\ref{tab:closest-work} compares the interaction and evidence dimensions most relevant to the present study. A dash means that the dimension was not a reported capability or empirical focus of the cited work.

The systems also differ in how conversational state enters answer generation. ViDscribe describes its question-answering interface as conversational VQA; its reported answer-time inputs include the current user query, video timestamp, video AD, and representative frames, while prior question--answer turns are not described as inputs to the answering model \cite{cheema2026vidscribe}. SPICA and Describe Now provide participant-directed description or exploration rather than multi-turn question answering \cite{ning2024spica,cheema2025describe}, while Branch Explorer supports participant-controlled 360° viewpoint and head-turn exploration without conversational question answering \cite{xu2025branch}. These systems motivate distinguishing several related capabilities: retaining prior dialogue as answer-time context, allowing viewpoint or temporal exploration, and supporting follow-up questions whose interpretation depends on earlier conversational turns.

\begin{table*}[!tp]
  \caption{Comparison with closely related peer-reviewed viewer-facing systems.
  \textbf{Time}: viewers can initiate additional description, exploration, or inquiry at a participant-selected playback time;
  \textbf{360}: viewers can select a viewpoint within 360° content;
  \textbf{Head}: head turning changes the visual information accessed during the same paused interaction episode;
  \textbf{Hist.}: prior user/system question--answer turns are supplied to the answer model as context for a later question;
  \textbf{Coref.}: the study supports and empirically analyzes follow-up questions whose interpretation depends on earlier conversational turns;
  \textbf{Past-Ev.}: the study examines questions that require visual evidence from an earlier playback state rather than only the currently available frame; \textbf{Past-Ev.} concerns question answering across playback time rather than ordinary rewind or temporal navigation.
  \textbf{E2E}: evaluation spans spoken input/automatic speech recognition (ASR), visual-evidence adequacy, and answer correctness.
  ``Limited'' indicates a related but narrower mechanism, and ``--'' indicates that the capability or analysis is not reported.}
  \label{tab:closest-work}

  \centering
  \small
  \setlength{\tabcolsep}{2.5pt}

\begin{tabular}{p{3cm}ccccccc}
    \toprule
    \textbf{Approach}
    & \textbf{Time}
    & \textbf{360}
    & \textbf{Head}
    & \textbf{Hist.}
    & \textbf{Coref.}
    & \textbf{Past-Ev.}
    & \textbf{E2E} \\
    \midrule

    SPICA \cite{ning2024spica}
    & Yes
    & --
    & --
    & --
    & --
    & --
    & -- \\

    \rowcolor{lightgray}
    Describe Now \cite{cheema2025describe}
    & Yes
    & --
    & --
    & --
    & --
    & --
    & -- \\

    ViDscribe \cite{cheema2026vidscribe}
    & Yes
    & --
    & --
    & --
    & --
    & Limited
    & Limited \\

    \rowcolor{lightgray}
    Branch Explorer \cite{xu2025branch}
    & Yes
    & Yes
    & Yes
    & --
    & --
    & --
    & -- \\

    \textbf{This study}
    & \textbf{Yes}
    & \textbf{Yes}
    & \textbf{Yes}
    & \textbf{Yes}
    & \textbf{Yes}
    & \textbf{Yes}
    & \textbf{Yes} \\

    \bottomrule
  \end{tabular}
\end{table*}

Together, this work enables viewers to control when additional information is requested, what form it takes, or where they explore. A remaining challenge is evidence continuity: a follow-up question may refer to a person, action, or event encountered in an earlier conversational turn, another viewing direction, or an earlier moment of the video. Which of these dependencies matter in practice, however, depends on the questions viewers choose to ask and how those questions evolve during interaction. User control therefore does not by itself guarantee that the evidence available to the answering system is sufficient for a correct response \cite{yee2025better}, particularly because multimodal models may perform differently on broad scene descriptions and specific follow-up questions \cite{gonzalez2026multimodal}.

\subsection{Accessible 360° Video and Virtual Reality}

Accessible VR research addresses low-vision enhancement, nonvisual navigation, social cues, scene understanding, and developer tools \cite{zhao2019seeingvr,kreimeier2020blindwalkvr,collins2023guide,jung2024accessible,chen2025envisionvr,killough2025vrsight,wang2025understanding}. AI systems such as EnVisionVR and VRSight support scene interpretation or description in VR \cite{chen2025envisionvr,killough2025vrsight}, and an AI guide can provide visual interpretation and navigation assistance in social VR \cite{collins2024ai}. These systems establish multimodal and conversational assistance in immersive environments, but they do not center questions whose supporting visual evidence may belong to an earlier time in continuously advancing recorded media.

Work on 360° media supports AD authoring, collaboration with BLV contributors, and interfaces for exploring beyond a fixed camera path \cite{chang2022omniscribe,jiang2023beyond,lee2024viewer2explorer,xu2025branch}. Panoramic reasoning, auditory cues, and haptics can also convey spatial information \cite{froehlich2025streetviewai,mendes2025exploring,guerreiro2023design,li2025comparing}. Our earlier framework proposed spatial, view-dependent, and explorative AD for VR musical performances \cite{dang2024towards,dang2026omnidirectional}. Following our prototype demonstration \cite{dang2024musical}, a study of dance and instrumental clips found that Spatial AD supported exploration, while View-Dependent AD helped viewers locate and selectively inspect performers \cite{dang2026spatial}. Unlike Spatial AD and View-Dependent AD, which determine where descriptions are heard or which authored descriptions are delivered, \system allows viewers to determine what information is requested. Here, we examine what BLV viewers ask when they choose the playback moment, viewing direction, and question.

That choice makes the participant's viewing direction part of the evidence available for answering a question. A description can be correct for one sector of a panorama but incomplete for the surrounding scene, and a head turn can change the visual evidence available for resolving a reference. We therefore treat changes in viewing direction as interaction events.

\subsection{Evidence Needs in Conversational Visual Assistance}

Conversational visual assistance allows BLV users to request information interactively, but users may have limited means to verify whether an answer is grounded in the relevant visual evidence. Prior work reports uncertainty, inaccurate expectations of system capability, efforts to challenge errors, and privacy concerns \cite{tang2025everyday,adnin2024look,alharbi2024misfitting,sharma2025before,mathis2025lifeinsight}. Retaining conversational context can support follow-up interaction, while hidden, stale, or incorrectly applied context can also reduce trust \cite{yan2025remembering}.

Conversational systems can expose their capabilities and communicate limitations when available evidence is insufficient \cite{chan2025design,brachman2025building,reimann2025transparent,cheng2025designing}. This is important because fluent responses can exceed what the supplied evidence supports \cite{kaate2025you}, while retrieval and verification mechanisms can improve grounding at the cost of additional latency \cite{abolnejadian2025ainsight,maslych2025mitigating}. These findings motivate examining not only whether a model produces a correct answer, but what dialogue and visual evidence users' questions actually require and whether that evidence is available when the question is asked.

We therefore distinguish two problems often grouped under ``AI accuracy'': whether the answering model used the supplied evidence correctly, and whether the system supplied the evidence needed to answer the question in the first place. Our analysis therefore uses participants' naturally arising inquiries to understand the evidence needs of conversational AD: when conversation history and the current captured view were sufficient, what additional sources participants' questions required, and what these requirements imply for future systems.

\section{Explorative AD: Design and Development}
\label{sec:system}

\subsection{Interaction concept and design goals}
Building on our earlier conversational AD demonstration \cite{dang2025personalized}, \system supports participant-driven inquiry in a 360° VR musical through a pause--ask--resume interface. Viewers control when to pause, what to ask, whether to turn toward another part of the scene, and whether to ask a follow-up before resuming. Controls were designed for nonvisual use, while audio and haptic cues communicated listening, answering, follow-up, and resume states.

\subsection{Personalization through preview and revision}
\label{subsec:personalization-development}

Before the headset session, participants completed an 18-question survey on description content and delivery preferences. Their selections and free-text responses were compiled into an AD prompt and text-to-speech (TTS) configuration, then reviewed through transcripts and audio previews from three musical scenes. Participants could request revisions before approving the profile used during the study. Appendix Tables~\ref{tab:personalization-questionnaire}, \ref{tab:profile-schema}, \ref{tab:voice-descriptors}, and~\ref{tab:personalization-workflow} document the questionnaire, profile mapping, voice options, and calibration workflow, respectively.

\subsection{Accessible interaction flow}

Seated participants used Meta Quest Touch controllers. Every accepted \textbf{A}, \textbf{B}, \textbf{Y}, or \textbf{X} press produced haptic confirmation. \textbf{A} paused or resumed the video and music. While paused, \textbf{B} captured the participant's head-pose-aligned view, began an inquiry, and played the participant-matched prompt ``I'm listening.'' After the generated answer finished, the system asked, ``Would you like to ask more?'' \textbf{Y} began another turn, recapturing the current view while retaining dialogue history; \textbf{X} ended the exchange, played ``Thanks for chatting. Enjoy the performance,'' and resumed from the same media time. The listening, follow-up, and resume prompts used the same participant-approved voice/style profile as generated AD. Requiring a pause separated performance audio from generated speech. Table~\ref{tab:state-machine} summarizes the runtime states and accessible transitions.

\begin{table*}[!tp]
  \caption{Explorative AD Runtime States and Accessible Transitions}
  \label{tab:state-machine}
  \centering
  \small
  \begin{tabularx}{\textwidth}{p{2.6cm}p{1.6cm}p{5cm}X}
    \toprule
    \textbf{State} & \textbf{Participant action} & \textbf{System action} & \textbf{Accessible feedback / next state} \\
    \midrule
    Playing & Press A & Pause video and music at current media time & Haptic confirmation; Paused \\
    \rowcolor{lightgray}Paused & Press A & Resume video and music from the same media time & Haptic confirmation; Playing \\
    Paused & Press B & Capture egocentric frame and begin inquiry & Haptic confirmation; matched ``I'm listening'' cue; Listening \\
    \rowcolor{lightgray}Listening & Ask a question & Record until 1.5~s silence; save WAV & Status cue; Transcribing \\
    Transcribing & None & Convert speech to English text & On valid text, Generating; on failure, remain paused and invite retry \\
    \rowcolor{lightgray}Generating / speaking & Listen & Combine profile, question, frame, and history; generate and speak in the approved voice/style & Matched ``Would you like to ask more?'' cue; Follow-up decision \\
    Follow-up decision & Press Y & Recapture current view and record another turn & Haptic confirmation; matched listening cue; return to Listening with conversation history retained \\
    \rowcolor{lightgray}Follow-up decision & Press X & Save conversation; restart video and music & Haptic confirmation; matched ``Thanks for chatting. Enjoy the performance'' cue; Playing \\
    \bottomrule
  \end{tabularx}
\end{table*}

\subsection{Generating answers and handling follow-ups}

\begin{figure*}[!tp]
  \centering
  \includegraphics[width=0.92\textwidth]{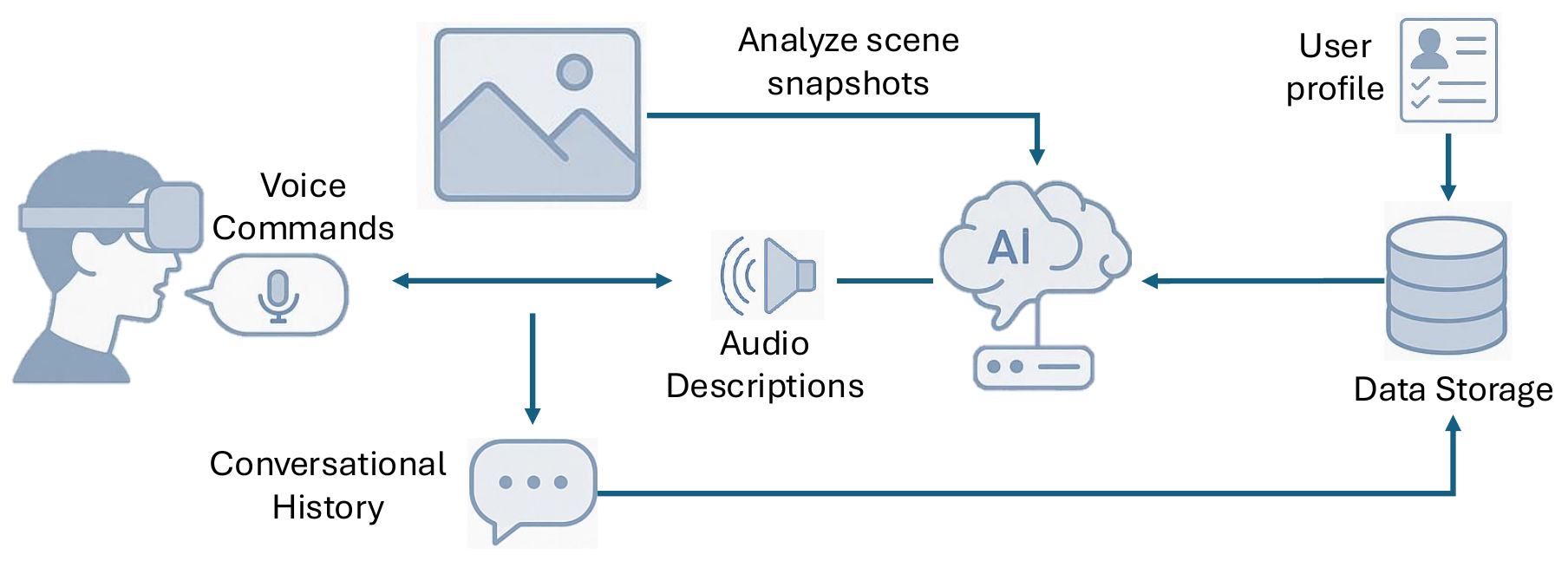}
  \caption{\rev{\system pipeline. Each answer uses the question, participant-approved profile, dialogue history, and current head-aligned image. Earlier images or video intervals were not retrieved.}}
  \Description{A system diagram shows the interaction between a VR headset wearer, an AI model, and data storage. The viewer provides spoken questions and receives generated audio descriptions. A snapshot aligned with the viewer's current head direction supplies visual information to the AI model. The participant-approved personalization profile and conversation history provide additional context for generating responses. Conversation records are retained for subsequent exchanges.}
  \label{fig:pipeline}
\end{figure*}

Figure~\ref{fig:pipeline} illustrates the evaluated speech-to-answer pipeline. For each question, \texttt{gpt-4o-transcribe} transcribed the spoken request, which was combined with the approved profile, recent dialogue history, and a newly captured head-aligned image for \texttt{gpt-5.2}. Response text was streamed to \texttt{gpt-4o-mini-tts} so speech could begin before generation completed. Follow-ups retained dialogue history and recaptured the participant's current view.

Thus, recent dialogue history was available to the answering model for connected turns, but the visual evidence supplied at answer time was the newly captured current view. The evaluated implementation did not retrieve an earlier captured view or source-video interval as additional visual evidence for a question.

\subsection{Logging}
\label{subsec:logging}
The system saved headset orientation every 0.1~s, Unity events, questions, answers, the exact views sent to the answering model, conversation histories, and researcher observations. Together, these records allowed us to analyze each question and answer in context. Appendix Tables~\ref{tab:runtime-pipeline} and~\ref{tab:runtime-timing} report the runtime configuration and timing, respectively.

\section{Study Design and Methods}
\label{sec:evaluation}

\subsection{Participants}
We recruited adults who self-identified as blind or having low vision through prior-study contact lists and email or letter outreach distributed by blindness organizations and technology groups. Participants received a \$50 Amazon gift card.

Fifteen BLV adults aged 26--79 (M=45.0, Mdn=42) participated; six had previously used VR. The sample varied in gender, visual condition, and onset of visual impairment (Table~\ref{tab:participants}).

\begin{table*}[!tp]
\caption{Self-Reported Participant Demographics. All Names Are Pseudonyms}
\label{tab:participants}
\centering
\newcolumntype{M}[1]{>{\centering\arraybackslash}m{#1}}
\small
\setlength{\tabcolsep}{3pt}
\begin{tabularx}{\textwidth}{M{1.4cm}M{0.65cm}M{0.8cm}M{2.1cm}M{2.4cm}M{1.5cm}X}
\toprule
\textbf{Participant (pseudonym)} & \textbf{Age band} & \textbf{Gender} & \textbf{Race / Ethnicity} & \textbf{Education} & \textbf{Onset of visual impairment} & \textbf{Condition of visual impairment} \\
\midrule
\texttt{Rita}   & 60s & Female & White or Caucasian & Graduate or professional degree & 50s & Severe low vision \\
\rowcolor{lightgray}\texttt{Evan} & 30s & Male   & White or Caucasian & Bachelor’s degree & At birth & No light perception / Total blindness \\
\texttt{Maya} & 30s & Female & White or Caucasian & Graduate or professional degree & At birth & Partial vision \\
\rowcolor{lightgray}\texttt{Liam} & 20s & Male & White or Caucasian & Bachelor’s degree & At birth & No light perception / Total blindness \\
\texttt{Aisha} & 30s & Female & Black or African American & Graduate or professional degree & At birth & Severe low vision \\
\rowcolor{lightgray}\texttt{George} & 60s & Male & White or Caucasian & Graduate or professional degree & 50s & Near-total low vision \\
\texttt{Ken} & 40s & Male & Asian & Bachelor’s degree & Childhood & Light perception only \\
\rowcolor{lightgray}\texttt{Helen} & 70s & Female & White or Caucasian & Bachelor’s degree & Adolescence & Severe low vision \\
\texttt{Sofia} & 40s & Female & Hispanic or Latino/a/x & Graduate or professional degree & Adolescence & Light perception only \\
\rowcolor{lightgray}\texttt{Arun}   & 30s & Male   & Asian              & Graduate or professional degree & Childhood & No light perception / Total blindness \\
\texttt{Priya}  & 40s & Female & Asian & Graduate or professional degree & Adolescence & No light perception / Total blindness \\
\rowcolor{lightgray}\texttt{Noah} & 30s & Male & White or Caucasian & Bachelor’s degree & At birth & No light perception / Total blindness \\
\texttt{Tanya}  & 50s & Female & Black or African American & Some college & At birth & Severe retinitis pigmentosa; minimal light/dark perception \\
\rowcolor{lightgray}\texttt{Agnes} & 70s & Female & White or Caucasian & Bachelor’s degree & 50s & Severe low vision \\
\texttt{Zoe} & 20s & Female & Black or African American & Bachelor’s degree & At birth & No light perception / Total blindness \\
\bottomrule
\end{tabularx}
\par\smallskip
{\small\raggedright
  \textit{Note.} “Graduate or professional degree” includes MA, MS, MBA, Ph.D., JD, MD, DDS, etc.\par
}
\end{table*}

\subsection{Study design and interpretation}
\label{subsec:rationale}
We used a two-stage, within-participant \textbf{baseline-to-augmentation design}. Because RQ1 asks what participants seek beyond production AD, participants first experienced production AD and then repeated the excerpt with the same track plus inquiry (Explorative AD). Inquiry can reveal visual information that affects later judgments and cannot be ``unlearned,'' so presenting Explorative AD first would contaminate the authored baseline. The resulting questions therefore capture information participants still chose to seek after receiving production AD. Appendix Table~\ref{tab:conditions} summarizes the operational differences between conditions.

\rev{Because augmentation was always second and bundled repetition, pausing, inquiry, personalization, and generated speech, paired ratings describe the complete augmented repeat and cannot isolate any feature's effect.}

\subsection{Stimuli}
\label{subsec:stimuli}
Both stages used the same approximately 113-s excerpt from \emph{Mamma Mia! --- Waterloo 360 Music Video} \cite{universal2018waterloo}, with original audio and production AD. We selected this information-dense scene because continuous singing, ensemble choreography, changing actions, costumes, and activity distributed across the 360° view provided multiple plausible inquiry targets while limiting space for additional continuous narration. Using one shared excerpt held source events, authored AD, and playback timing constant for question-level analysis. Appendix Table~\ref{tab:stimuli} provides stimulus details and Appendix~\ref{app:traditional-ad-script} the production AD script.

\subsection{Procedure}
\subsubsection{Remote preparation and profile calibration}
Participants remotely completed the audio-supported survey described in Section~\ref{subsec:personalization-development}. They reviewed the compiled prompt and three scene-specific transcript--audio previews, then approved or revised the profile before installation of the profile and cues.

\subsubsection{Setting and accessible onboarding}
\begin{figure*}[!tp]
  \centering
  \includegraphics[width=\textwidth]{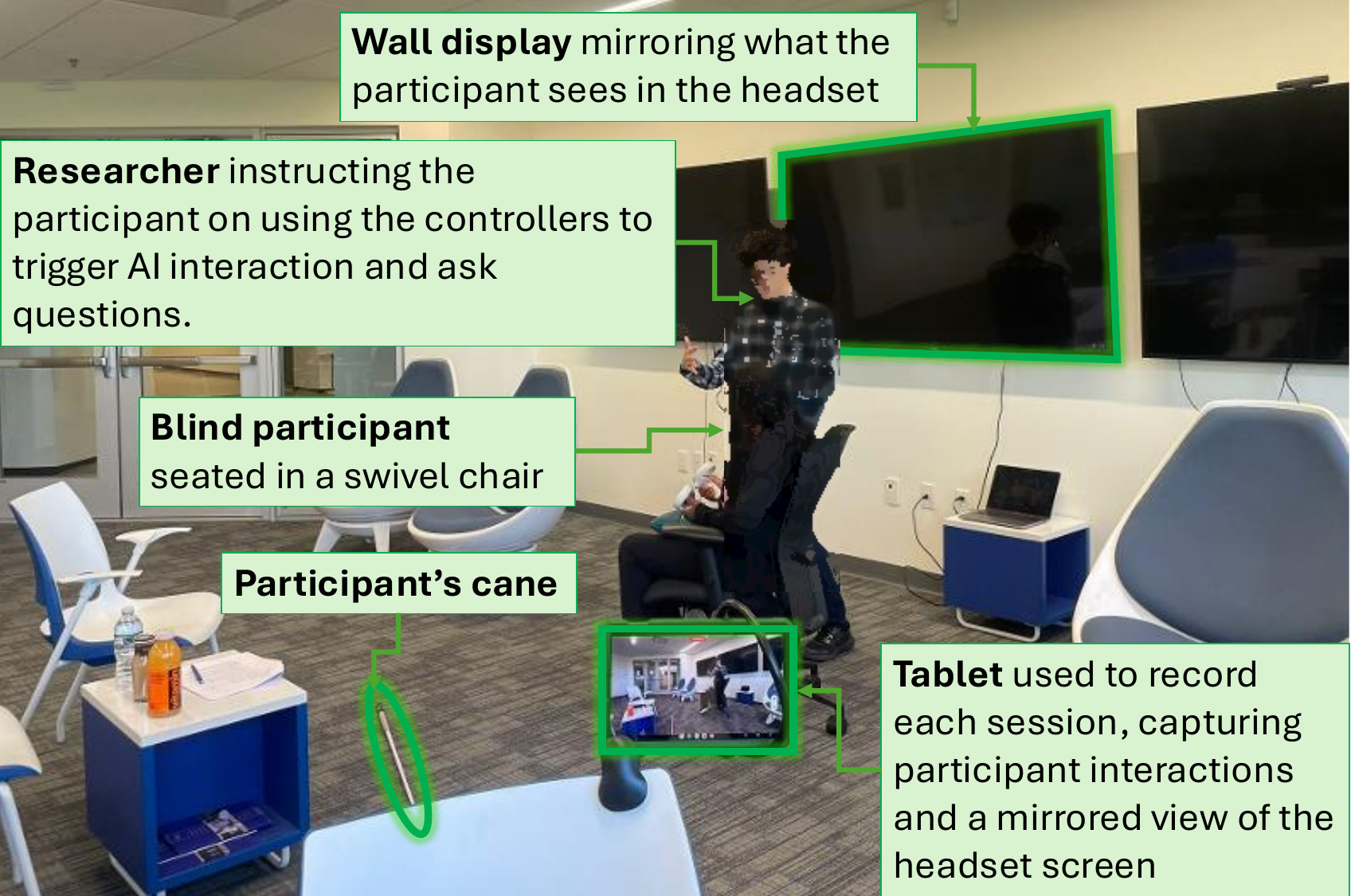}
  \caption{Accessible laboratory setup. The participant remained seated in a swivel chair, the researcher monitored the mirrored headset view, and the participant used tactilely identifiable controller buttons to operate Explorative AD.}
  \Description{An annotated photograph shows the experimental laboratory. A blind participant wearing a VR headset sits in a swivel chair and holds controllers. A researcher stands beside the participant and explains how to operate the controller buttons to initiate AI interactions and ask questions. A wall-mounted display mirrors the participant's headset view. The participant's cane rests nearby, and a tablet records participant interactions and the mirrored headset view. The seated arrangement allows the participant to turn their head and body while the researcher monitors the experience.}
  \label{fig:exp-setup}
\end{figure*}

Sessions lasted up to 60 minutes. Participants sat in a swivel chair with a Meta Quest headset and Touch controllers (Figure~\ref{fig:exp-setup}). The researcher described and fitted the equipment with permission, confirmed comfort, and mirrored the headset view for monitoring. Participants could pause, repeat training, take breaks, or withdraw.

Participants were offered practice with the A/B/Y/X interaction using the separate 360° video \emph{On-Stage at Broadway's ``Waitress''} until comfortable; one participant declined practice after correctly explaining the controls.

\rev{Before the study, we explained that the system used conversation history and an image captured from the participant's current viewing direction. Participants could ask any number or type of questions, including those the prototype might not answer well, so that we could examine information needs beyond its current capabilities.}

\subsubsection{Study sequence}
Participants completed the baseline viewing and questionnaire, then repeated the excerpt with Explorative AD after an optional break. They could turn, pause, ask any spoken question, and ask follow-ups; the researcher monitored comfort. Common and augmentation-only questionnaire items and a semi-structured interview followed.

\subsubsection{Ethics}
The institutional IRB approved the study, and participants gave informed consent. Logs used participant pseudonyms. Raw audio, views, and logs were encrypted and restricted to the research team. Consent disclosed research use. Participants could request deletion of local and API-associated data.

\subsection{Analytic approach}
All participants completed every item. Seven construct-informed statements appeared after both stages and were analyzed separately because they did not form a validated scale \cite{witmer1998measuring,lessiter2001cross,o2018practical,hone2000towards,holmes2019usability,schmeidler2001adding,hattich2020hear}. We report medians, IQRs, change directions, exact signed-rank tests with Holm correction, and rank-biserial correlations with participant-bootstrap 95\% confidence intervals. Augmentation-only items are descriptive with Wilson intervals. Appendix Tables~\ref{tab:questionnaire-common-items} and~\ref{tab:questionnaire-stage-items} document the questionnaire items, Table~\ref{tab:sign-sensitivity} reports sensitivity checks, and Table~\ref{tab:measures} summarizes the mixed-methods evidence.

\paragraph{Interaction-trace analysis.}
For 111 questions, we retained the automatic and corrected transcripts. Speech recognition was coded Exact, Close, Partial, or Mismatch; Exact and Close preserved intent. Answer accuracy was judged against the model-received question using applicable views, video intervals, and conversation. End-to-end success also required intent-preserving recognition. Question types were multi-label. We separately coded contextual dependence, pause position, and reorientation. Appendix Tables~\ref{tab:trace-question-codes} and~\ref{tab:conversation-interaction-codebook} define the codes.

Two researchers independently recoded all questions using transcripts, answers, views, interaction state, dialogue, and source-video intervals when needed. They coded context dependence, overall accuracy, image groundedness, and multi-label errors. Overall accuracy used all applicable reference evidence; groundedness used only the captured participant view. Appendix Tables~\ref{tab:answer-quality-codebook} and~\ref{tab:error-type-codebook} define the quality and error codes. Reliability preceded consensus resolution. Appendix Table~\ref{tab:reliability-audit} reports agreement and reliability measures \cite{krippendorff2018content}; unresolved judgments were Unverifiable.

\paragraph{\rev{Additional follow-up and successful-exchange analyses.}}
\rev{We revisited the 57 questions asked after another question within the same pause. Two researchers reviewed the preceding exchange and classified each follow-up as new information, elaboration, repair, or ambiguous, discussing differences to reach agreement (Appendix Table~\ref{tab:followup-intent-codebook}). Separately, we repeated the question-type, context-dependence, and pause-position summaries for the 49 questions with fully correct answers and Exact or Close transcriptions, retaining the original codes.}

\paragraph{Interview analysis.}
We created one pseudonymized case transcript per participant (932 turns) and conducted design-oriented reflexive thematic analysis \cite{bowman2023using,braun2023toward}. One researcher memoed each case and coded 101 excerpts before developing four themes; a second checked excerpts, themes, and boundaries. We sought traceable interpretation rather than inter-coder agreement and retained divergent cases \cite{braun2023toward,o2014standards}. Appendix~\ref{app:qual-audit} provides the audit trail, including the qualitative codebook in Tables~\ref{tab:qual-codebook-a} and~\ref{tab:qual-codebook-b}.

\section{Results}
\label{sec:results}
\subsection{Participants selected and refined personalized AD profiles}
\subsubsection{Participants selected substantially different content and delivery profiles}

\begin{figure*}[!tp]
  \centering
  \includegraphics[width=0.98\textwidth]{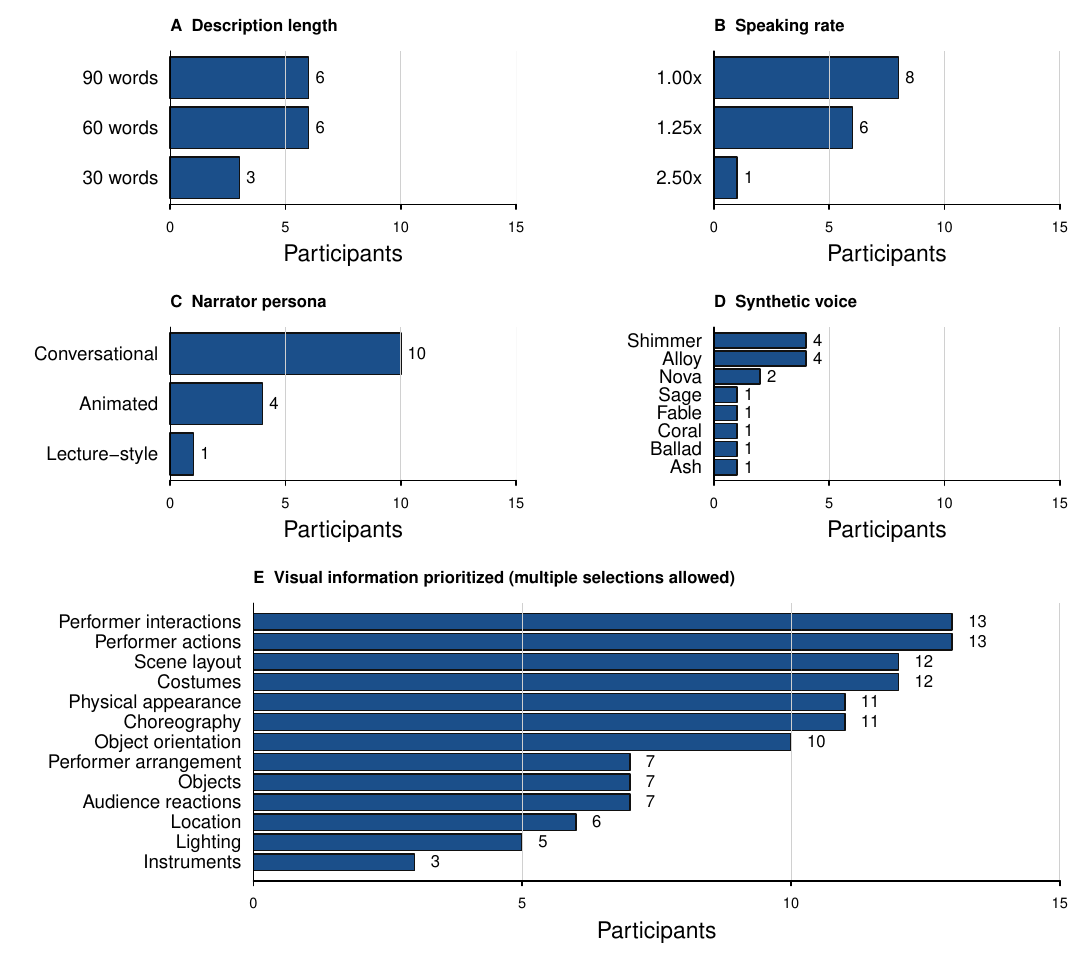}
  \caption{Participant-selected content and delivery settings. Panels A--D show mutually exclusive choices for description length, speaking rate, narrator persona, and synthetic voice. Panel E shows visual-information priorities; participants could select multiple priorities, so counts do not sum to 15.}
  \Description{Five horizontal bar-chart panels summarize the finalized personalization preferences of 15 participants. Panel A, description length: 90 words, six participants; 60 words, six; and 30 words, three. Panel B, speaking rate: normal speed, eight participants; 1.25 times normal speed, six; and 2.5 times normal speed, one. Panel C, narrator persona: conversational, ten participants; animated, four; and lecture-style, one. Panel D, synthetic voice: Shimmer and Alloy, four participants each; Nova, two; and Sage, Fable, Coral, Ballad, and Ash, one each. Panel E, visual-information priorities: performer interactions and performer actions, 13 participants each; scene layout and costumes, 12 each; physical appearance and choreography, 11 each; object orientation, ten; performer arrangement, objects, and audience reactions, seven each; location, six; lighting, five; and instruments, three. Panels A through D represent mutually exclusive selections. Panel E allows multiple selections. The distributions illustrate substantial individual variation in preferred description content and delivery.}
  \label{fig:personalization-preferences}
\end{figure*}

The preferences reported below describe the finalized profiles after the survey, three-scene preview, and participant-revision process. Figure~\ref{fig:personalization-preferences} summarizes the 15 participant preference profiles. Description targets were 30 words (3 participants), 60 (6), or 90 (6); speaking rates were normal (8), approximately \(1.25\times\) (6), or approximately \(2.5\times\) (1). Eight of 11 voices were selected, with no voice chosen by more than four participants. Personas were conversational (10), animated (4), or lecture-style (1); accents and emotional styles also differed. Multi-select priorities were led by performer actions and interactions (13 each), followed by layout and costumes (12 each), appearance and choreography (11 each), and object orientation (10); Figure~\ref{fig:personalization-preferences} shows the remaining choices.

\subsubsection{Participants refined voice, pace, and detail}
Eight of the 15 participants approved the first set of three preview scenes without requesting changes. The other seven requested a revision or provided a more specific preference before the viewing session. Approvals included Helen's ``The samples are wonderful!'' and Evan's assessment that the samples ``sound great.'' Priya also praised the voice, pace, and amount of detail, noting that the descriptions sounded as though they were spoken by a person rather than an AI, while still requesting the context-sensitive pacing described below. Together, the feedback shows that a participant could consider the previews acceptable while continuing to refine how the profile should work in different scenes.

The requested changes show that personalization involved more than selecting a preferred voice. Aisha requested an increase from normal speed to approximately \(1.25\times\). George found all three clips clear but described one voice as too serious and another as too young. Agnes rejected high-pitched, ``cutesy,'' and British-accented delivery while still wanting the narration to convey excitement when appropriate. Arun preferred the most neutral of the three descriptions. Priya preferred quicker, more excited delivery during musical action but a steadier pace for descriptions of people.

\subsection{How participants asked questions while watching the musical}
\subsubsection{Participants often asked several questions before resuming playback.}
Participants asked the system a total of 111 questions about the musical. The median was 5 questions (IQR 4--9; range 3--21). We grouped consecutive questions asked during the same playback pause into a \emph{question sequence}. Participants produced 54 such sequences, with an average of 2.06 questions per sequence (median 1; range 1--6). Thus, 54 questions were the first question asked after playback was paused, while the remaining 57 questions (51.4\%) were later questions asked before playback resumed.

We also examined what participants did between consecutive questions. In 32 cases, participants turned their heads and then began a new question sequence after pausing playback again. In eight cases, they began a new sequence without a recorded change in viewing direction. Within an ongoing sequence, participants reoriented before asking another question in five cases and remained facing the same direction in 52 cases. These patterns suggest that participants used the system not only to request a single description, but also to ask follow-up questions and explore a paused scene in greater detail.

\subsubsection{\rev{Most follow-ups sought new or additional information.}}
\label{subsec:followup-intent}
\rev{Of the 57 within-pause follow-ups, 14 (24.6\%) sought new information, 27 (47.4\%) requested elaboration, 11 (19.3\%) attempted repair, and five (8.8\%) were ambiguous. For example, ``What kind of dance movements are they doing?'' was coded as elaboration, while ``What do you mean by interacting, doing what?'' was coded as repair because it requested clarification of a vague answer. Thus, 41/57 (71.9\%) sought new or additional information, or 41/52 (78.8\%) when ambiguous cases were excluded. Repair occurred, but most follow-ups reflected viewers' interest in discovering new information or exploring a topic in greater detail. The intention codes describe why viewers appeared to ask a follow-up, whereas the contextual-dependence codes below describe what earlier information was needed to interpret or answer the question.}

\subsubsection{Many questions depended on earlier conversation or playback.}
We examined the wording and meaning of each question to determine whether it could be understood from the question and the currently visible scene alone. Sixty of the 111 questions (54.1\%) could not: they depended on something mentioned earlier in the conversation or something shown earlier in the musical. For example, Priya's question, ``Where exactly is she seated?'' depended on her preceding question about the woman in the wheelchair. Liam's question, ``What is happening right now in between the parts where there is singing?,'' required information about events unfolding over time rather than only the current paused image.

We identified four ways in which questions depended on context. First, participants asked for more detail about something previously mentioned, which we coded as \emph{follow-up elaboration} (41 questions), as when Liam asked, ``Can you tell me more about the ballroom style dance?'' Second, they used words such as \emph{he}, \emph{she}, \emph{they}, or \emph{that}, or omitted information that could be recovered only from an earlier exchange; we coded these cases as \emph{coreference or ellipsis} (33), as in Priya's ``Where exactly is she seated?'' Third, they asked how the scene had changed or referred to an earlier moment in the musical, coded as \emph{change or comparison} (11), as in Priya's ``Which direction [was] the guy walking?'' Finally, they asked the system to clarify or confirm an earlier answer, coded as \emph{clarification or confirmation} (3), as when Tanya asked, ``Did you say there was a wheelchair there?'' These categories could overlap because a question could depend on context in more than one way. For example, ``Where exactly is she seated?'' both requested additional detail and used \emph{she} to refer to the woman mentioned in the preceding exchange.

Asking another question during the same playback pause did not always mean that the question depended on earlier context. Of the 57 questions asked after another question in the same pause, 39 depended on prior context. Conversely, 21 context-dependent questions were the first question asked during a new pause because they referred to an earlier conversation or an earlier moment in the musical. We therefore distinguished between a question's \emph{position} in a pause sequence and whether its \emph{meaning} depended on prior context.

\subsubsection{Participants asked about specific aspects of the performance.}
\begin{figure*}[!tp]
  \centering
  \includegraphics[width=0.96\textwidth]{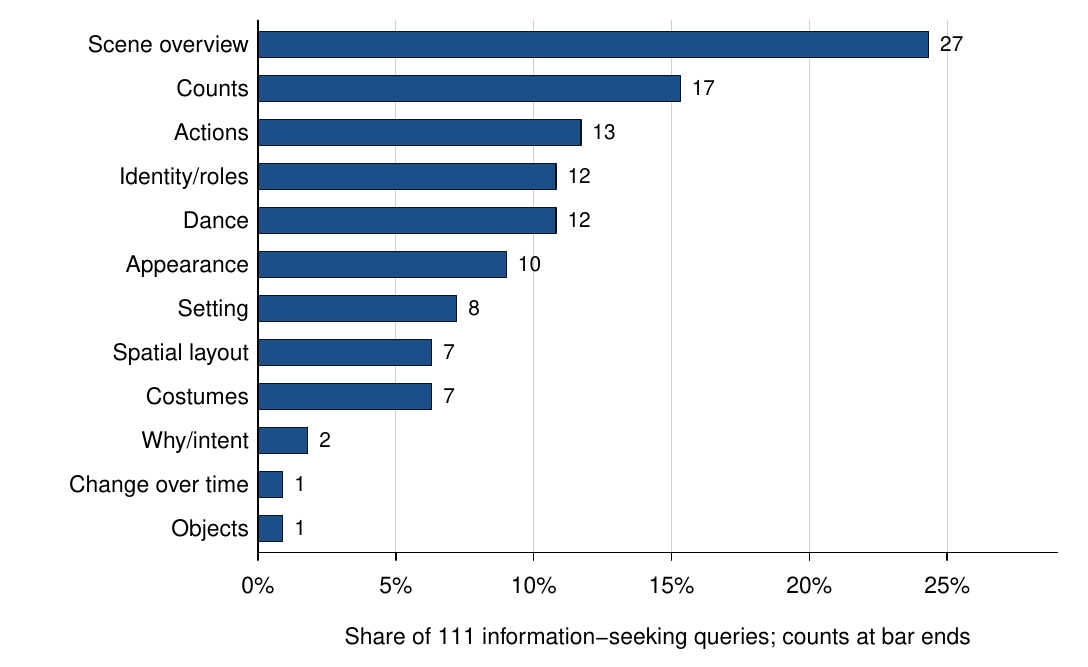}
  \caption{Information sought through Explorative AD. Question types are multi-label, so percentages can sum above 100\%.}
  \Description{A horizontal bar chart presents the information types assigned to 111 participant questions. In descending frequency, the categories are scene overview, 27; counts, 17; actions, 13; identity or roles, 12; dance or choreography, 12; appearance, ten; setting, eight; spatial layout, seven; costumes, seven; why or intent, two; change over time, one; and objects, one. The horizontal axis represents the percentage of all analyzed questions, and each bar is labeled with its count. Categories can overlap because questions could receive multiple information-type codes. The distribution shows that participants requested a variety of specific visual details in addition to general scene descriptions.}
  \label{fig:explorative-information-needs}
\end{figure*}

Questions concerned overviews (27), counts (17), actions (13), identities or roles (12), dance (12), appearance (10), setting (8), spatial layout (7), and costumes (7); motives, change, and objects were rare (Figure~\ref{fig:explorative-information-needs}). Overall, 84 of 111 went beyond an overview. Table~\ref{tab:question-type-examples} gives examples.

\begin{table*}[!tp]
  \caption{Representative participant questions for each information type. Question types were coded as multi-label, so a question could contribute to more than one category. The examples illustrate the scope of each category rather than every question assigned to it.}
  \label{tab:question-type-examples}
  \centering
  \footnotesize
  \begin{tabularx}{\textwidth}{p{3.2cm}X}
    \toprule
    \textbf{Information type} &
    \textbf{Representative participant questions} \\
    \midrule

    Scene overview &
    ``What am I looking at?'' \newline
    ``Can you describe the scene?'' \\

    \rowcolor{lightgray}
    Counts &
    ``How many singers are there?'' \newline
    ``How many dance couples are here?'' \\

    Actions &
    ``What are the two women doing?'' \newline
    ``What are people doing now?'' \\

    \rowcolor{lightgray}
    Identity or roles &
    ``Who is on stage?'' \newline
    ``Who is that guy?'' \\

    Dance or choreography &
    ``What kind of dance movements are they doing?'' \newline
    ``Could you give me more details on the dance they're performing?'' \\

    \rowcolor{lightgray}
    Appearance &
    ``Can you describe the soloist?'' \newline
    ``How old does she appear to you?'' \\

    Setting &
    ``Where is this singing taking place?'' \newline
    ``What era does this setting appear to be from?'' \\

    \rowcolor{lightgray}
    Spatial layout &
    ``How far are they apart from each other?'' \newline
    ``Where is the woman in the wheelchair?'' \\

    Costumes &
    ``What are the cast members wearing?'' \newline
    ``Tell me about the dancers' costumes.'' \\

    \rowcolor{lightgray}
    Why or intent &
    ``Why have they gone inside the bakery?'' \newline
    ``What is the purpose of them sitting there?'' \\

    Change over time &
    ``Has there been any movement among those present since I last chatted with you?'' \newline
    ``Can you tell me if there are any significant changes I may not know to ask about?'' \\

    \rowcolor{lightgray}
    Objects &
    ``What's in the cart?'' \newline
    ``Are there any props on the stage?'' \\

    \bottomrule
  \end{tabularx}
\end{table*}

\subsection{How well the system recognized and answered participants' questions}
We next evaluated the complete question-answering pipeline: whether speech recognition captured participants' intended questions, how accurately the system answered different types of questions, and whether answer quality changed over the course of a conversation.

\subsubsection{Speech recognition usually captured the intended question.}
Of the 111 analyzed questions, speech recognition transcribed 96 exactly and produced six \emph{Close} transcripts: transcripts with minor wording differences that retained the participant's intended question. For example, Zoe's ``Are the actors dancing?'' was transcribed as ``Are actors dancing?'' Together, these 102 questions (91.9\%) retained the participant's intended request. Three transcripts were \emph{Partial}, meaning that they omitted part of the request. For example, Aisha asked, ``Describe the scene. Who is around?,'' but the transcript retained only ``Describe the scene.'' The remaining six were \emph{Mismatch} cases in which the recognized question differed substantially from what the participant said.

Of 111 answers, 53 (47.7\%) were fully correct for the model-received text. Four followed Partial or Mismatch transcriptions and therefore did not fully answer the intended question. Requiring both intent-preserving transcription (Exact or Close) and a fully correct answer yielded 49 end-to-end successes (44.1\%). This measure evaluates the complete speech-to-answer pipeline.

\subsubsection{\rev{Detailed and context-dependent questions also appeared in successful exchanges.}}
\label{subsec:successful-exchanges}
\rev{Among the 49 end-to-end successful questions, 31 (63.3\%) sought details beyond a scene overview, 26 (53.1\%) depended on earlier conversation or playback, and 21 (42.9\%) were later questions within a pause (Appendix Table~\ref{tab:successful-exchanges}). These information needs therefore remained visible when failed answers were excluded. Importantly, even when the system successfully addressed participants' intended questions, viewers sought specific details and continued to draw on information established earlier in the interaction or performance. The distribution nevertheless differed: overviews accounted for 36.7\% of successful questions versus 24.3\% overall, while identity or role questions accounted for 2.0\% versus 10.8\%. Successful exchanges support the presence of detailed and contextual inquiry, but do not preserve every question type's relative frequency.}

\subsubsection{Answer quality varied by question type.}
Table~\ref{tab:trace-performance} summarizes answer quality across question types and interaction conditions. Of the 111 answers, 53 (47.7\%) fully and correctly answered the model-received question, while 26 answered it partially. Thus, 79 answers (71.2\%) addressed at least part of the request supplied to the answering model. The remaining outcomes included 20 refusals, in which the system explicitly stated that it could not provide the requested information. For example, when Maya asked, ``Can you describe this performer?,'' the system responded, ``I don't know who the performer is.'' Six responses did not provide the requested information. For example, Helen asked, ``Tell me about the orchestra,'' but the system gave a general definition of an orchestra rather than describing the orchestra in the performance. Three answers directly addressed the question but contained incorrect information. For example, when Tanya asked, ``How many people are sitting at the tables?,'' the system answered, ``Three people are sitting at the tables,'' but this count was incorrect. Three responses were coded Unverifiable under the criteria in Appendix~\ref{app:trace-audit}.

\begin{table*}[!tp]
  \caption{Descriptive answer performance for central interaction contrasts and frequent question types. Question-type rows overlap. ``Correct/partial'' is not called correct; it indicates that the response addressed at least part of the request.}
  \label{tab:trace-performance}
  \centering
  \small
  \begin{tabularx}{\textwidth}{p{3.0cm}Xrrr}
    \toprule
    \textbf{Grouping} & \textbf{Level} & \textbf{Queries} & \textbf{Fully correct, n (\%)} & \textbf{Correct/partial, n (\%)} \\
    \midrule
    Context need & Current-view / no contextual dependency & 51 & 26 (51.0) & 38 (74.5) \\
    \rowcolor{lightgray}Context need & Context-dependent & 60 & 27 (45.0) & 41 (68.3) \\
    Turn position & First question in pause episode & 54 & 32 (59.3) & 42 (77.8) \\
    \rowcolor{lightgray}Turn position & Later question before playback resumed & 57 & 21 (36.8) & 37 (64.9) \\
    Question type & Scene overview / summary & 27 & 21 (77.8) & 26 (96.3) \\
    \rowcolor{lightgray}Question type & Counts & 17 & 6 (35.3) & 11 (64.7) \\
    Question type & Actions / activities & 13 & 6 (46.2) & 9 (69.2) \\
    \rowcolor{lightgray}Question type & Dance / choreography & 12 & 7 (58.3) & 12 (100.0) \\
    Question type & Identity / roles & 12 & 2 (16.7) & 2 (16.7) \\
    \rowcolor{lightgray}Question type & Appearance / attributes & 10 & 2 (20.0) & 4 (40.0) \\
    \bottomrule
  \end{tabularx}
\end{table*}

\begin{figure*}[!tp]
  \centering
  \includegraphics[width=0.96\textwidth]{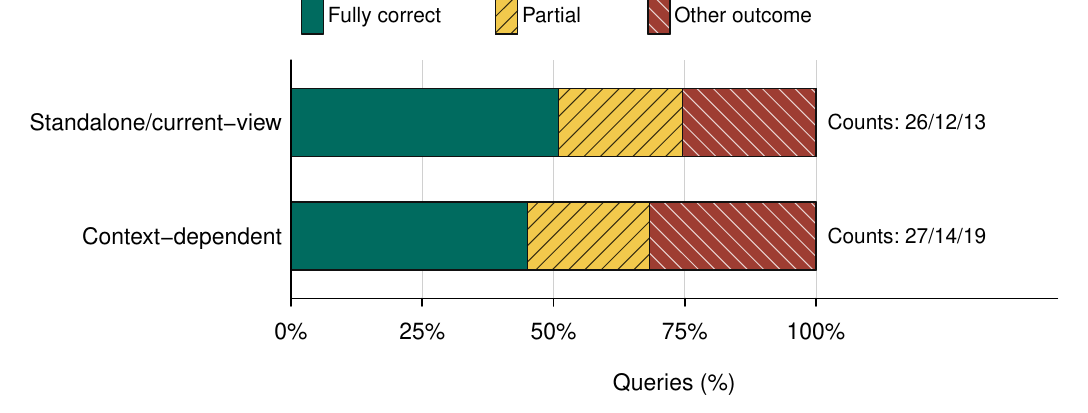}
  \caption{Answer quality by whether the question required earlier conversational or playback context. The bars show fully correct, partial, and other outcomes for 51 current-view questions and 60 context-dependent questions. Counts are presented to the right of each bar in the same order as the legend. Patterns provide a non-color distinction among outcomes.}
  \Description{Two horizontal stacked bar charts compare answer outcomes for standalone or current-view questions and context-dependent questions. Among 51 standalone questions, 26 received fully correct answers, 12 received partial answers, and 13 had other outcomes. Among 60 context-dependent questions, 27 received fully correct answers, 14 received partial answers, and 19 had other outcomes. Fully correct answers accounted for 51.0 percent of standalone questions and 45.0 percent of context-dependent questions. Different colors and hatch patterns distinguish fully correct, partial, and other outcomes.}
  \label{fig:explorative-answer-quality}
\end{figure*}

We separately examined whether factual claims in the answers were supported by the captured image. This analysis applied to 90 answers that made assessable factual claims. Of these, 73 (81.1\%) were fully supported by the image, seven were partially supported, and ten included claims that could not be verified from the image. None contained a claim that was directly contradicted by the image. The percentage of supported answers was therefore higher than the percentage of fully correct answers. This difference occurred because visual groundedness concerns whether the evidence supports an answer's claims, whereas correctness also concerns whether those claims address the requested information. For example, an accurate description of a performer's clothing does not necessarily answer a question about their identity. An answer can therefore be visually grounded without fully satisfying the viewer's information need. Figure~\ref{fig:explorative-answer-quality} compares answer quality for questions that could be answered from the current view and questions that depended on earlier conversation or playback.

Success also varied substantially by the type of information requested. The system provided at least a partial answer to 26 of the 27 scene-overview questions (96.3\%) and all 12 questions about dance or choreography. It was much less successful with questions about identity or roles, providing at least a partial answer to only 2 of 12 questions (16.7\%). It provided at least a partial answer to 4 of 10 questions about appearance (40.0\%).

\begin{figure*}[!tp]
  \centering
  \includegraphics[width=0.96\textwidth]{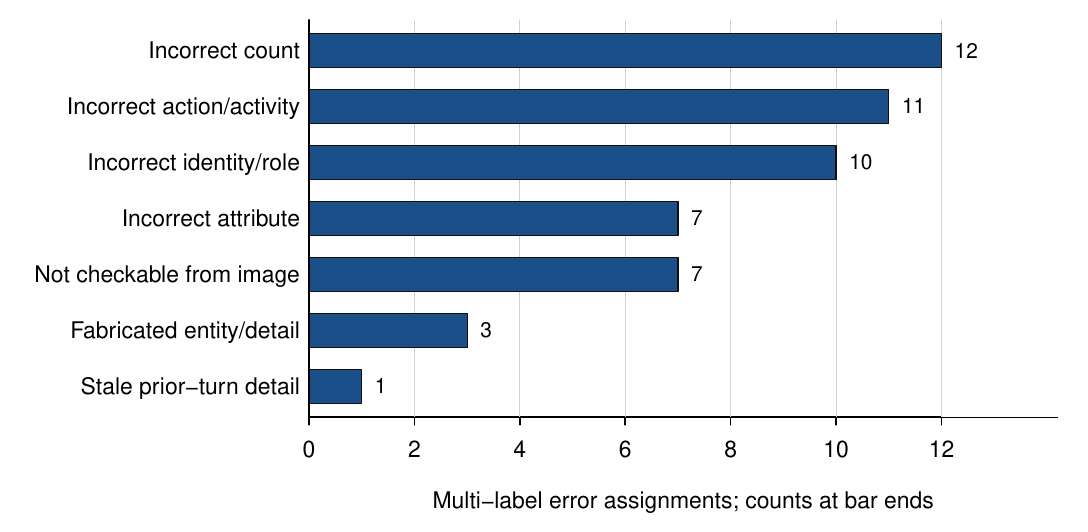}
  \caption{Errors identified in answers to the 111 questions. Thirty-six questions received at least one error code, and one answer could receive multiple codes. Labels and counts are displayed directly on the chart.}
  \Description{A horizontal bar chart summarizes seven observed error categories. Incorrect counts were most frequent, with 12 assignments, followed by incorrect actions or activities with 11, incorrect identities or roles with ten, incorrect attributes with seven, claims not checkable from the captured image with seven, fabricated entities or details with three, and stale information from an earlier conversational turn with one. Thirty-six of the 111 questions received at least one error code. Multiple error codes could be assigned to the same response.}
  \label{fig:explorative-failure-modes}
\end{figure*}

We also coded specific errors in the answers. Because one answer could contain more than one error, these categories overlap. Thirty-six questions received at least one error code. The most frequent errors involved incorrect counts (12 questions), actions or activities (11), identities or roles (10), and personal or visual attributes (7). Seven answers made claims that could not be verified from the captured image, three introduced a person, object, or detail that was not present, and one repeated a detail from an earlier scene (Figure~\ref{fig:explorative-failure-modes}).

\subsubsection{Later questions in a conversation were less often fully answered.}
Questions that depended on earlier conversation or playback were slightly less successful than questions that could be answered from the current view alone. The system fully answered 27 of 60 context-dependent questions (45.0\%), compared with 26 of 51 current-view questions (51.0\%). When partial answers were also included, the corresponding rates were 68.3\% and 74.5\%.

A larger difference appeared between the first and later questions asked during the same playback pause. The system fully answered 32 of 54 first questions (59.3\%), compared with 21 of 57 later questions (36.8\%). When we accounted for the fact that participants contributed different numbers of questions, later questions were estimated to be 26.3 percentage points less likely to receive a fully correct answer. However, the confidence interval was wide and included no difference (95\% CI [\(-54.6\), 2.4]). The comparison was not statistically significant after adjusting for multiple tests (adjusted \(p=.438\)); neither were the other exploratory contrasts (all adjusted \(p\geq.234\); Appendix Table~\ref{tab:trace-exploratory-contrasts}).

We therefore cannot conclude that asking follow-up questions caused answer quality to decline. Nevertheless, because participants frequently asked multiple questions during the same pause and later questions received fewer fully correct answers in this sample, future evaluations should test how well an intelligent AD system maintains accuracy across extended conversations.

\subsection{Participants reported greater ability to picture actions and understand events after the Explorative AD viewing}
\begin{figure*}[!tp]
  \centering
  \includegraphics[width=0.98\textwidth]{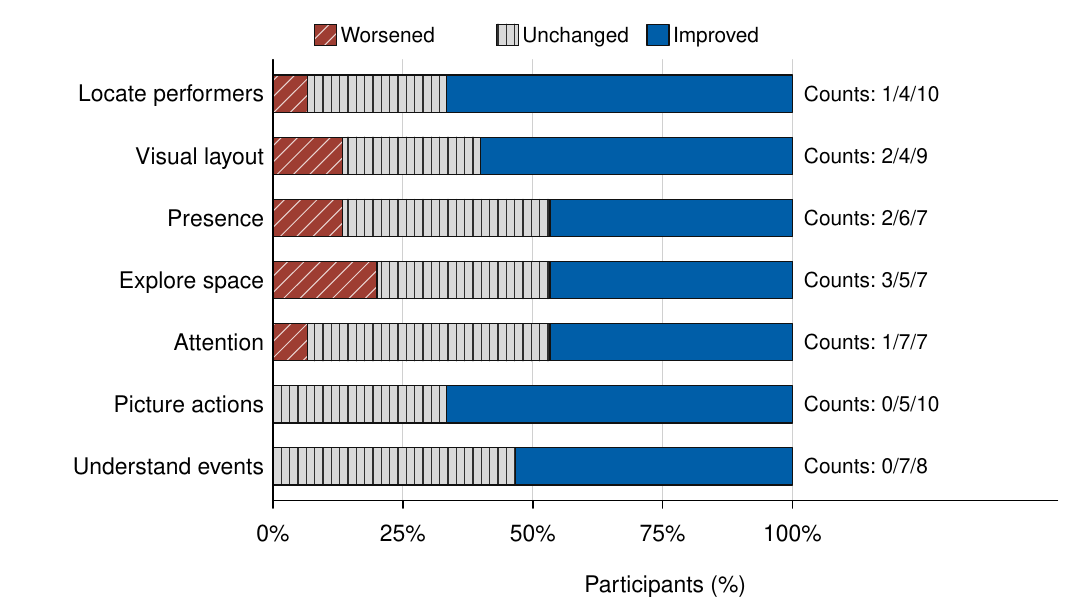}
  \caption{Paired direction of change from the authored baseline to the augmented repeat viewing on seven common questionnaire items (15 participants). These within-person changes describe reported added support under fixed exposure, not a causal condition effect. Right-side values are participant counts in the legend order Worsened/Unchanged/Improved.}
  \Description{Seven horizontal stacked bars show changes in individual questionnaire ratings between the production AD baseline and the augmented repeat viewing for 15 participants. Counts are presented in the order worsened, unchanged, and improved. Locating performers: one, four, and ten. Visual layout: two, four, and nine. Presence: two, six, and seven. Exploring space: three, five, and seven. Attention: one, seven, and seven. Picturing performers' actions: zero, five, and ten. Understanding events: zero, seven, and eight. Improved ratings outnumbered worsened ratings for every item. No participant reported a lower rating for picturing actions or understanding events. Colors and hatch patterns distinguish the three directions of change. These distributions describe within-participant rating changes under the fixed viewing order.}
  \label{fig:explorative-paired-direction}
\end{figure*}

Participants rated seven common items after the production AD stage and again after the  \system stage. As a descriptive summary of the 105 paired ratings (15 participants $\times$ 7 items), 58 increased after the  \system viewing, 38 remained unchanged, and nine decreased (Figure~\ref{fig:explorative-paired-direction} and Table~\ref{tab:paired-results}). We analyzed each item separately because the ratings from the same participant were not independent and the seven items did not constitute a single scale.

\begin{table*}[!tp]
  \caption{Paired item-level change from authored baseline to augmented repeat viewing. Positive \(r_{rb}\) denotes a higher rating after augmentation, not an isolated AI or personalization effect.}
  \label{tab:paired-results}
  \centering
  \footnotesize
  \begin{tabularx}{\textwidth}{
    >{\raggedright\arraybackslash}p{2.2cm}
    >{\centering\arraybackslash}p{2.0cm}
    >{\centering\arraybackslash}p{2.0cm}
    >{\centering\arraybackslash}p{1.2cm}
    >{\centering\arraybackslash}p{0.9cm}
    >{\centering\arraybackslash}p{0.9cm}
    >{\centering\arraybackslash}X}
    \toprule
    \textbf{Item} & \textbf{Authored baseline Mdn [IQR]} & \textbf{Augmented repeat Mdn [IQR]} & \textbf{\(-\) / \(=\) / \(+\)} & \textbf{Exact \(p\)} & \textbf{Holm \(p\)} & \textbf{\(r_{rb}\) [bootstrap 95\% CI]} \\
    \midrule
    Locate performers & 3 [1.5, 3] & 4 [3, 5] & 1 / 4 / 10 & .021 & .107 & .76 [.24, 1.00] \\
    \rowcolor{lightgray}Visual layout & 3 [1, 3] & 4 [3, 5] & 2 / 4 / 9 & .041 & .164 & .71 [.19, 1.00] \\
    Presence & 3 [3, 4] & 4 [3, 5] & 2 / 6 / 7 & .148 & .297 & .58 [\(-.11\), 1.00] \\
    \rowcolor{lightgray}Explore space & 4 [3, 4.5] & 4 [4, 5] & 3 / 5 / 7 & .195 & .297 & .49 [\(-.18\), 1.00] \\
    Attention & 4 [3, 4.5] & 5 [4, 5] & 1 / 7 / 7 & .047 & .164 & .83 [.33, 1.00] \\
    \rowcolor{lightgray}Picture actions & 3 [2, 3.5] & 5 [3.5, 5] & 0 / 5 / 10 & .002 & \textbf{.014} & 1.00 [1.00, 1.00] \\
    Understand events & 4 [2, 4.5] & 5 [4, 5] & 0 / 7 / 8 & .008 & \textbf{.047} & 1.00 [1.00, 1.00] \\
    \bottomrule
  \end{tabularx}
  \par\smallskip
  {\footnotesize\raggedright
    \textit{Note.} \(r_{rb}\) denotes the rank-biserial correlation; positive values indicate higher ratings after the Explorative AD viewing. ``\(-\) / \(=\) / \(+\)'' reports the numbers of participants whose ratings decreased, remained unchanged, or increased. Exact two-sided signed-rank tests enumerate sign assignments after removing zero differences and use midranks for tied absolute differences. Holm correction covers all seven items. Confidence intervals are participant-level percentile bootstrap intervals from 50,000 paired resamples.\par
  }
\end{table*}

\rev{After Holm correction for seven comparisons, increases remained significant for picturing performers' actions (median 3 to 5; adjusted \(p=.014\)) and understanding events (median 4 to 5; adjusted \(p=.047\)). For both items, every changed rating increased. The remaining five items showed no significant differences after correction (Table~\ref{tab:paired-results}).}

\rev{These results describe the complete augmented repeat viewing. Because all participants received production AD first, higher ratings may reflect repeated exposure, the added features, or both; they cannot be attributed to AI or personalization alone.}

\subsection{Participants valued asking questions, while other experience ratings were more mixed}
\begin{figure*}[!tp]
  \centering
  \includegraphics[width=0.98\textwidth]{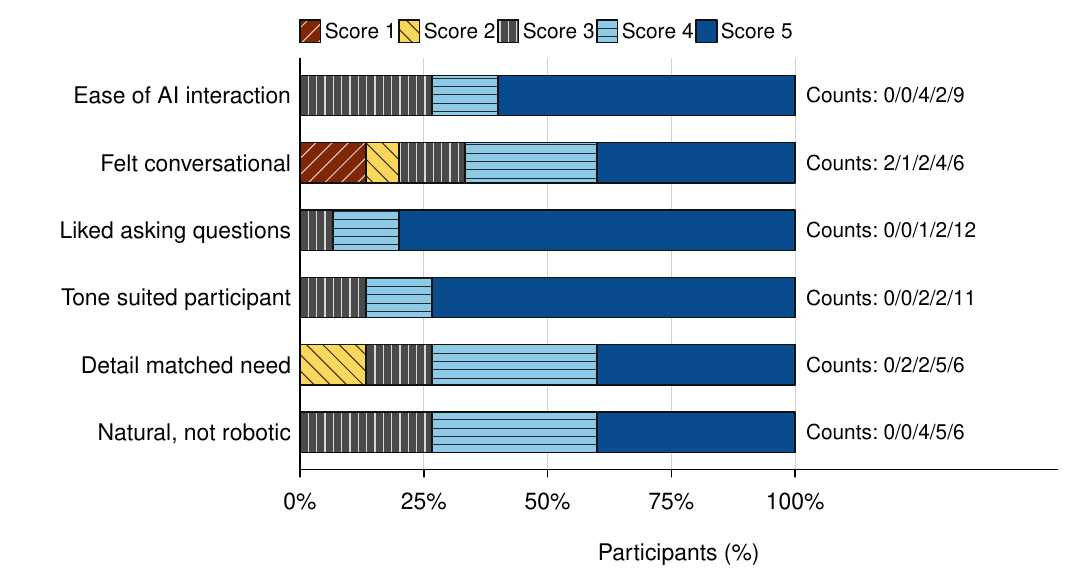}
  \caption{Complete response distributions for the six Explorative-only items (15 participants). The right-side values are participant counts in score order 1--5.}
  \Description{Six horizontal stacked bars show the distributions of five-point questionnaire ratings from 15 participants after the Explorative AD viewing. Counts below are given in score order from one, strongly disagree, to five, strongly agree. Ease of AI interaction: zero, zero, four, two, and nine. Felt conversational: two, one, two, four, and six. Liked asking questions: zero, zero, one, two, and 12. Tone suited the participant: zero, zero, two, two, and 11. Detail matched needs: zero, two, two, five, and six. Natural rather than robotic: zero, zero, four, five, and six. The strongest agreement concerned the opportunity to ask questions, with 14 participants agreeing or strongly agreeing. Perceptions of conversational quality were more varied. Colors and hatch patterns distinguish the five response categories.}
  \label{fig:explorative-distribution}
\end{figure*}

Participants rated six aspects measured only after the  \system viewing. All items used a five-point response scale; we treated ratings of 4 or 5 as agreement. Figure~\ref{fig:explorative-distribution} shows the complete response distributions, and Table~\ref{tab:explorative-only} reports descriptive summaries.

\begin{table}[!tbp]
  \caption{Explorative-only ratings with descriptive uncertainty.}
  \label{tab:explorative-only}
  \centering
  \small
  \begin{tabularx}{\linewidth}{Xccc}
    \toprule
    \textbf{Item} & \textbf{Mdn [IQR]} & \textbf{Score 4--5, \(n\) (\%)} & \textbf{Wilson 95\% CI} \\
    \midrule
    Ease of AI interaction & 5 [3.5, 5] & 11 (73.3) & [48.0, 89.1] \\
    \rowcolor{lightgray}Felt conversational & 4 [3, 5] & 10 (66.7) & [41.7, 84.8] \\
    Liked asking questions & 5 [5, 5] & 14 (93.3) & [70.2, 98.8] \\
    \rowcolor{lightgray}Tone suited participant & 5 [4.5, 5] & 13 (86.7) & [62.1, 96.3] \\
    Detail matched need & 4 [3.5, 5] & 11 (73.3) & [48.0, 89.1] \\
    \rowcolor{lightgray}Natural, not robotic & 4 [3.5, 5] & 11 (73.3) & [48.0, 89.1] \\
    \bottomrule
  \end{tabularx}
\end{table}

Fourteen participants (93.3\%) liked asking questions, including 12 who strongly agreed. Thirteen agreed that the assistant's tone suited them, and eleven each agreed that interaction was easy, detail matched their needs, and speech sounded natural. Conversational quality was more mixed: ten agreed, two were neutral, and three disagreed. Full distributions and uncertainty appear in Figure~\ref{fig:explorative-distribution} and Table~\ref{tab:explorative-only}.

\subsection{Interviews showed both the value and the demands of asking questions}

\begin{table*}[!tp]
  \caption{Four themes from the post-session interviews. Case coverage indicates that at least one excerpt from a participant contributed to the theme.}
  \label{tab:qual-themes}
  \centering
  \small
  \begin{tabularx}{\textwidth}{p{3.0cm}p{5.2cm}X}
    \toprule
    \textbf{Theme (case coverage)} & \textbf{Subthemes} & \textbf{Main result} \\
    \midrule
    Questions filled gaps in production AD (15/15) & Missing details about settings, people, actions, and choreography in production AD; value of retaining production AD & Participants \rev{reported that some answers helped them picture the scene. They still valued production AD and described inquiry as an addition rather than a replacement.} \\
    \rowcolor{lightgray}Asking questions gave control but required effort (15/15) & Choosing when and where to pause; deciding what to ask; wording questions the system could answer & Participants valued choosing what to learn, but they had to manage the timing, viewpoint, and wording of each request. They also could not ask about visual details they did not know were present. \\
    Follow-up questions required the system to track view and time (12/15) & References to earlier answers, earlier views, and events unfolding over time & Dialogue history alone was insufficient when an answer depended on who or what had been mentioned, where the participant had been looking, or what had happened earlier. \\
    \rowcolor{lightgray}Participants wanted different voices and interaction styles (15/15) & Voice, speed, amount of detail, interaction cues, privacy, and companion-like versus concise responses & Delivery was part of accessibility, but there was no single preferred style. Some participants wanted a friendly companion; others wanted brief, functional responses. \\
    \bottomrule
  \end{tabularx}
\end{table*}

The interviews produced four themes (Table~\ref{tab:qual-themes}). Participants described how questions added missing visual information, but they also identified work that the interaction placed on them and information that the system could not reliably recover. They further differed in how they wanted the assistant to speak and behave. The case counts indicate how many participants contributed evidence to each theme; they should not be interpreted as the prevalence of a single opinion because a participant could express contrasting views within a theme.

\paragraph{Theme 1: Questions filled gaps in production AD}
Participants used questions to obtain details about settings, people, actions, and choreography that they had not received from the production AD track. Rita explained that answers about the restaurant helped her form a clearer picture of the scene:

\begin{quote}
\textbf{Rita:} \textit{``It explained the settings. It explained what the restaurant was like \ldots{} so you were able to create a much better picture of what the surroundings was like. \ldots{} The AI did a really good job at creating a picture in your head.''}
\end{quote}

Participants did not, however, describe the production AD as uniformly inadequate. Liam said that it was well placed and did not interfere with the music, while Noah, Priya, and Tanya described it as useful or thorough. The interview evidence therefore supports using questions to add personally relevant detail, not replacing the production AD track.

\paragraph{Theme 2: Asking questions gave participants control but also required effort.}
Pausing let participants ask for information without speaking over the music. It also required them to decide when to pause, where to look, what might be important, and how to phrase a question the system could answer. 

Maya described difficulty finding ``exactly how to word'' a question, and George noted that an action could pass before he had formulated one. Arun raised a different limitation: participants could not ask about a directorial choice or visual detail if they did not know it was present. Open-ended inquiry therefore increased control, but it did not remove the need for initial scene information that could reveal what was available to explore.

\paragraph{Theme 3: Follow-up questions required the system to track where and when participants were looking.}
Participants expected the assistant to connect a follow-up question with the person, object, view, and moment discussed previously. Agnes explained that she did not always know which part of the scene was in view when she paused:

\begin{quote}
\textbf{Agnes:} \textit{``When I push the button to pause, I don't always know where I'm pausing. \ldots{} I thought it could tell me what's here and here and here.''}
\end{quote}

Liam received general information that was not tied to the specific production. Priya was told that no one was dancing when the dancers mentioned earlier were outside the current view. Tanya wanted the system to explain what had changed after the wheelchair user moved away. These examples help explain why 60 of the 111 questions depended on earlier conversation or playback. Remembering the words in the dialogue was not enough when the answer also depended on an earlier view or moment in the performance.

\paragraph{Theme 4: Participants wanted different voices and interaction styles.}

Preferences for the assistant's style differed. Sofia wanted an exchange resembling a helpful companion, whereas Noah disliked repeated invitations to continue the conversation:

\begin{quote}
\textbf{Noah:} \textit{``I find that annoying. \ldots{} If you're doing a performance, just give me the details and that's it. \ldots{} But other people have different preferences.''}
\end{quote}

These contrasting preferences show that a natural-sounding voice does not imply one preferred conversational style. Some participants wanted friendly, companion-like interaction, while others wanted the assistant to provide the requested information and stop. Voice, response length, social language, and interaction cues therefore need to be adjustable separately.

\subsection{Interaction failures revealed evidence needs beyond conversation history}
Some questions required evidence that the system did not have. Liam asked what happened ``in between the parts where there is singing,'' and Priya asked which direction a man had been walking. Both questions concerned events unfolding over time, but the system received only a still image from the moment at which the participant asked the question. The responses were coded Unverifiable.

The system also had difficulty connecting follow-up wording to the relevant person or view. After asking about a woman in a wheelchair, Priya followed with, ``Where exactly is she seated?'' The system could not answer, even though \emph{she} referred to the woman discussed in the preceding exchange. Retaining the dialogue text was therefore not always enough to connect a pronoun with the person and visual evidence to which it referred.

In one case, earlier conversation introduced an error into a later scene. After Ken discussed a reported person with green hair, the system mentioned a man with green hair when answering a later, independent question (``What are we looking at?'') about a new restaurant view. We coded this response as incorrect because it carried an unsupported detail from the earlier exchange into the new scene. Counting produced a different error: when Tanya asked, ``How many people are sitting at the tables?,'' the system answered ``Three,'' but the captured image did not support that count. These interactions revealed needs for conversational evidence to resolve references, viewpoint-specific evidence to locate people and objects, temporal evidence to understand movement and change, and production information to resolve identities and roles. They also exposed visual counting errors that additional context alone would not resolve.

\section{Discussion}
\subsection{\rev{Participants valued inquiry but wanted different interaction styles}}
\rev{Fourteen of 15 participants liked asking questions, while ten found the assistant conversational. The interviews showed different preferences for companion-like or concise interaction. These findings support inquiry as a complement to production AD, extending work on viewer-directed video description \cite{ning2024spica,cheema2025describe,cheema2026vidscribe}.}

Participants differed in desired interaction style. Some wanted a companion-like exchange; others wanted brief, functional answers without repeated invitations. These preferences concern separable dimensions, including response length, relational language, proactive suggestions, follow-up prompts, and interaction cues. A natural voice should not force a social persona, and participants should be able to adjust these behaviors independently for different settings and privacy needs.

\rev{Control also imposed work: participants chose when to pause, where to look, and how to phrase questions. Production AD provides initial scene information that can prompt a question; \system lets viewers choose what more to explore. Because production AD must fit around dialogue and music, it cannot reveal every detail. As Arun noted, viewers cannot ask about details they do not know exist. Our related View-Dependent AD study also identified gaps in coverage and increased decision demands during self-directed exploration \cite{dang2026spatial}. Future systems could offer optional scene overviews, notices of important changes, or suggested topics, reducing discovery effort while preserving control over additional narration. For example, a brief cue indicating that a new performer has entered could prompt viewers to ask about their appearance, identity, or actions. The system would reveal opportunities for exploration while leaving viewers to decide which details to pursue.}

Questioning should require little repair work. The system should signal listening and processing nonvisually, accept short or incomplete questions, explain insufficient evidence, support quick clarification, and resume at the exact pause point. Users should also be able to request ``shorter,'' ``more detail,'' or ``say that differently'' without restarting \cite{li2026adcanvas,mishra2025tactalk}.

\subsection{Participant experiences suggest five design requirements for future systems}
Participants needed initial information before they knew what to ask, an easy way to pause and formulate a question, continuity across views and moments, clear limits on what the system could determine, and control over how answers were delivered. Prior research similarly shows that BLV users may need to verify or challenge AI output even when a system's capabilities and remembered information are difficult to examine \cite{alharbi2024misfitting,reimann2025transparent,yan2025remembering}.

Table~\ref{tab:main-commitments} translates these findings into five design requirements for future systems. These are design implications derived from this study. Appendix Tables~\ref{tab:needs-implications-a} and~\ref{tab:needs-implications-b} provide the complete mapping from the qualitative codes to these requirements.

\begin{table*}[!tp]
  \caption{\rev{Five design requirements derived from participant experiences and interaction failures.}}
  \label{tab:main-commitments}
  \centering
  \small
  \begin{tabularx}{\textwidth}{p{3.0cm}p{5.1cm}X}
    \toprule
    \textbf{Design requirement} & \textbf{Problem observed in the study} & \textbf{How a future system should respond} \\
    \midrule
    Retain production AD & Participants could not ask about a visual event if they did not know it was present; Aisha wanted ``the best of both worlds.'' & Keep \rev{production AD for initial orientation, with optional scene overviews, notices of important changes, or suggested topics that viewers can choose to explore.} \\
    \rowcolor{lightgray}Make questions easy to ask & An action could pass while a participant selected a view and formulated a question. & Pause at the exact media position, accept short or incomplete questions, retain a brief video interval before the pause, and resume from the same point. \\
    Remember the relevant person, view, and moment (Maintain spatiotemporal memory) & A follow-up such as ``Where exactly is she?'' depended on the person discussed earlier, the earlier view, and the time in the performance. & Link people and objects mentioned in the conversation to the view and time in which they appeared, and reset outdated scene information after playback resumes. \\
    \rowcolor{lightgray}Use evidence appropriate to the question & A still image could not show movement across the entire 360-degree scene. & Use an appropriate video interval, view, or production source; explain when the available evidence is insufficient. \\
    Support correction and personal preferences & Refusals, missing answers, excessive detail, and unwanted social prompts increased participant effort. & Keep the scene paused, explain what prevented an answer, offer a simple retry or resume option, and let users adjust voice, response length, cues, and social language separately. \\
    \bottomrule
  \end{tabularx}
\end{table*}

\subsection{Follow-up questions revealed evidence needs beyond the current image}
\rev{Participants used \system for both continued inquiry and repair (Section~\ref{subsec:followup-intent}). Context-dependent questions also appeared among successful exchanges (Section~\ref{subsec:successful-exchanges}).} Saving the dialogue text could support a request such as ``tell me more'' when the preceding answer contained the necessary information. However, image or text alone could not show movement, connect \emph{she} reliably to a person in an earlier view, or determine when information from a previous scene should no longer be used. Retaining more conversation is not necessarily helpful if outdated information is carried into a new scene and participants cannot inspect what the system remembers \cite{yan2025remembering}.

\subsection{Future systems should retrieve and verify evidence before answering}
\rev{Future conversational AD systems may need more than a transcript.} They should retain a record of the current session: recent images or video clips, playback time, the participant's viewing direction, production information, people and objects mentioned earlier, and links between questions and answers. When a participant asks a question, the system should retrieve the source that can actually support the answer. For example, a current image may support a scene overview, a recent video clip may support a question about movement, and authorized cast information may support a question about a performer's role.

This proposal adapts ideas from retrieval-augmented generation (RAG), systems that gather information while reasoning, and systems that check generated answers against evidence \cite{lewis2020retrieval,yao2022react,asai2024self,gou2024critic}. Related description and retrieval systems provide useful precedents \cite{chang2024worldscribe,froehlich2025streetviewai,abolnejadian2025ainsight,pal2026spica}. However, a 360-degree performance adds two requirements: evidence must be associated with both a moment in the video and a viewing direction, and the system must not search beyond sources appropriate to the participant's question. Its available operations might include retrieving a recent clip, inspecting another view captured during the same pause, checking authorized production information, or asking which person the participant means.

\begin{figure*}[!tp]
  \centering
  \includegraphics[width=\textwidth]{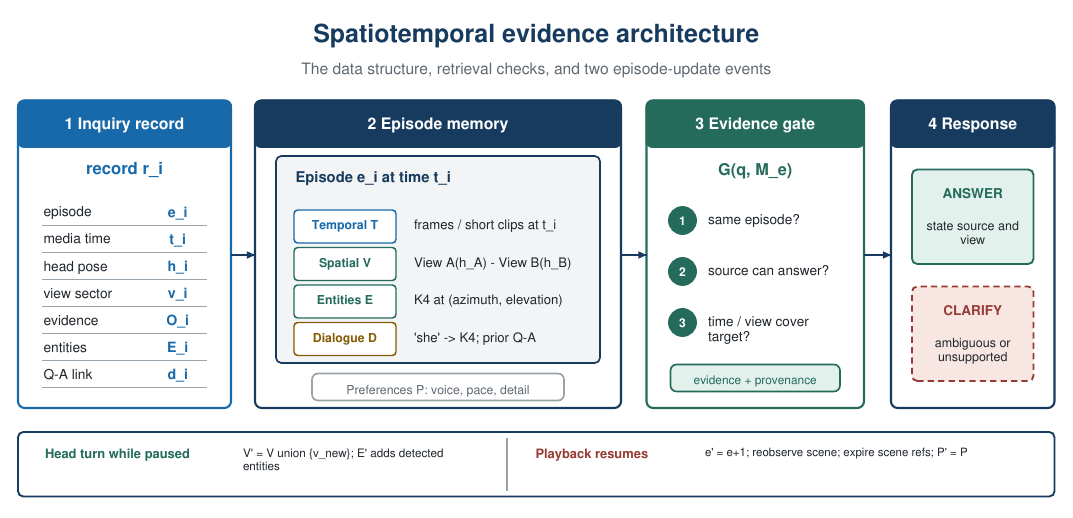}
  \caption{Proposed spatiotemporal evidence architecture for retrieving and checking evidence before answering.  An inquiry record $r_i$ is stored with the time (temporal evidence), spatial views, people and objects (entity anchors), and dialogue from the same pause/episode in memory $M_e$. The gate/check $G(q,M_e)$ determines whether a source can answer the question and covers the relevant pause, time, and view. The system then either provides an evidence-supported answer or asks for clarification. A head turn adds another view to the current pause; resuming playback starts a new episode and removes unsupported scene references while retaining delivery preferences.}
  \Description{A four-stage diagram illustrates a proposed architecture for retrieving and checking evidence before answering questions. The first stage creates an inquiry record containing the pause episode, media playback time, head direction, view sector, captured evidence, identified entities, and question-answer link. The second stage organizes these records into episode memory containing temporal evidence, spatial views, entity locations, and conversational references. Delivery preferences, including voice, pace, and detail, are stored separately. The third stage checks whether the retrieved evidence belongs to the relevant episode, whether the source can answer the question, and whether it covers the required time and viewing direction. The fourth stage either produces an evidence-supported answer identifying its source or requests clarification when the evidence is insufficient or ambiguous. A rule strip below the diagram shows that turning the head while paused adds another view and its detected entities. Resuming playback begins a new episode, requires renewed observation of the scene, and expires outdated scene references while preserving delivery preferences.}
  \label{fig:spatiotemporal-agent}
\end{figure*}

Figure~\ref{fig:spatiotemporal-agent} presents the proposed process. Each question creates an inquiry record $r_i$ that is stored with other information from the same pause in memory $M_e$. Before answering question $q$, an evidence gate $G(q,M_e)$ asks three things: Does the information come from the relevant episode (a pause)? Can that type of source answer the requested question type? Does it cover the target time and view? The system should answer only when these checks succeed. Otherwise, it should ask for clarification or explain that the available evidence is insufficient. Delivery preferences $P$ are stored separately so that they can persist without carrying unsupported scene information into a later answer.

To retain the context of a question, the system must record where the participant was looking and when the question was asked (\emph{spatiotemporal conversation memory}), not only what was said. For each inquiry $i$, we propose the record
\[
r_i=(e_i,t_i,h_i,v_i,O_i,E_i,d_i),
\]
where $e_i$ identifies the pause episode, $t_i$ is the media playback time, $h_i$ is the headset direction, $v_i$ is the visible part of the 360-degree scene, $O_i$ is the captured image or clip, $E_i$ lists recognized people and objects, and $d_i$ links the question with its answer. If the participant turns their head while playback remains paused, the system should add the new view without deleting the earlier one. When possible, a person or object should also be linked to an approximate position in the 360-degree scene and to the words used to refer to it. This record keeps four kinds of information distinct: what was said, where relevant people or objects appeared, which image or time interval supports an answer, and how the participant prefers answers to be delivered.

\begin{figure*}[!tp]
  \centering
  \includegraphics[width=\textwidth]{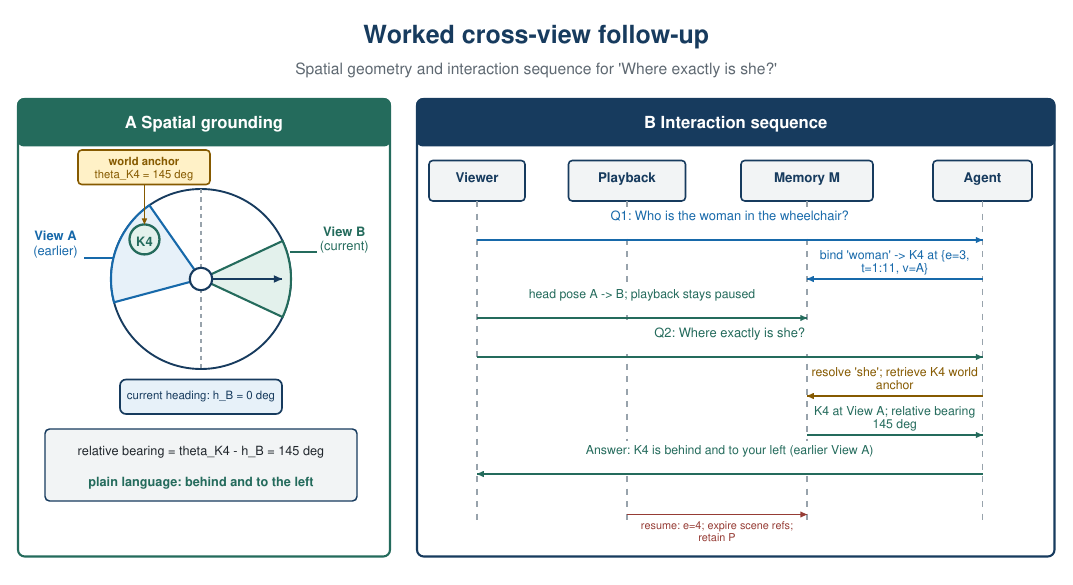}
  \caption{Proposed method for answering a follow-up about a person in an earlier view. Panel~A stores person K4 at a position in the 360-degree scene and compares that position with the participant's current head direction to produce a relative direction. Panel~B shows the interaction: the first question links the woman to K4 in view~A; turning the head adds view~B without deleting view~A; the follow-up \emph{she} is linked back to K4; and the system answers relative to the participant's current direction. Resuming playback starts a new episode and removes unsupported scene references while retaining delivery preferences.}
  \Description{Two panels illustrate how a proposed system could answer a follow-up question about a person in an earlier viewing direction. Panel A shows a top-down circular representation of the 360-degree environment. A person identified as entity K4 is located in earlier View A at a world-relative bearing of 145 degrees. The participant currently faces View B at zero degrees. The resulting relative bearing places the person behind and to the participant's left. Panel B shows a sequence of interactions among the viewer, playback system, memory, and AI agent. The viewer first asks who the woman in the wheelchair is. The system links the woman to entity K4 in View A during episode three at playback time one minute and 11 seconds. The viewer turns toward View B while playback remains paused and then asks, “Where exactly is she?” The proposed system resolves “she” to K4, retrieves the stored location, and describes the person's position relative to the viewer's current orientation. Playback subsequently resumes, beginning a new episode while retaining delivery preferences.}
  \label{fig:spatial-followup-example}
\end{figure*}

A follow-up such as ``Where exactly is she?'' illustrates how the record would be used. The system first links \emph{she} to the person discussed in the preceding exchange. It then retrieves that person's stored position and expresses it relative to the participant's current viewing direction. In Figure~\ref{fig:spatial-followup-example}, $\theta_{K4}$ represents the person's position in the 360-degree scene and $h_i$ represents the participant's current head direction. Their difference, $\rho_i=\operatorname{wrap}(\theta_{K4}-h_i)$, can be translated into plain language such as ``behind and to your left.'' The head turn adds view~B without deleting view~A, allowing \emph{she} to remain linked to the person in the earlier view. If more than one person could be meant, the system should ask a specific clarification, such as whether the participant means the woman in the earlier leftward view or the woman currently in front.

\begin{figure*}[!tp]
  \centering
  \includegraphics[width=\textwidth]{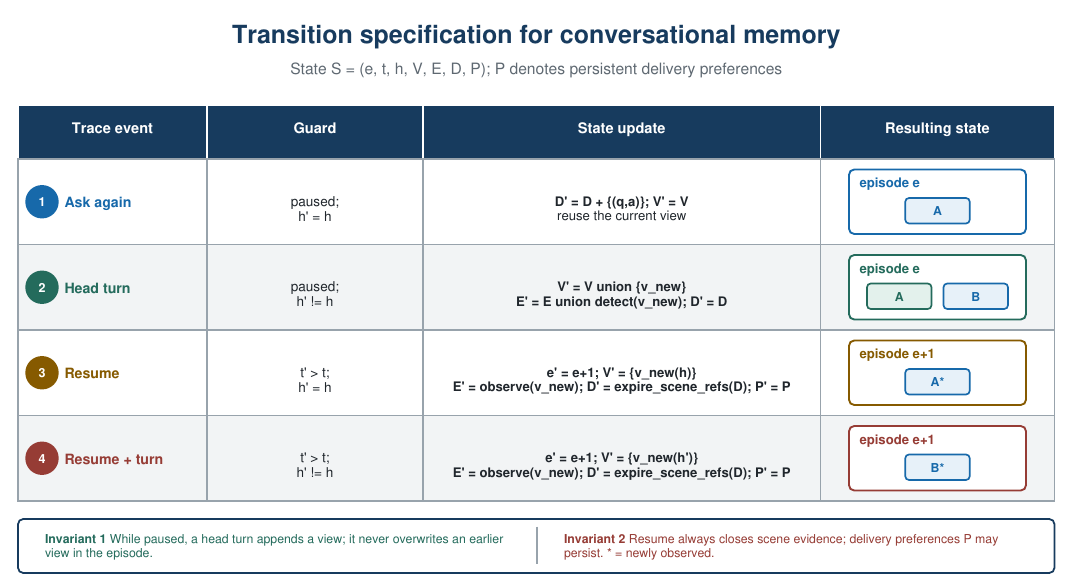}
  \caption{Transition specification for the four pause/heading patterns represented in the interaction trace. Each row gives the event, its guard, the proposed state update, and the resulting episode/view structure. While paused, asking again reuses the current view and a head turn appends a linked observation and its detected entities. After resume, both same-heading and turned-heading inquiries enter a new episode, re-observe scene evidence, and expire visually grounded dialogue references. The asterisk denotes a newly observed view.}
  \Description{A four-row transition diagram describes how a proposed conversational memory system responds to changes in playback state and head orientation. Each row presents an interaction event, the condition under which it occurs, the corresponding memory update, and the resulting state. Row one, ask again: while playback remains paused and head direction is unchanged, the system adds the new question-answer exchange and retains View A within the same episode. Row two, head turn: while playback remains paused, the system adds View B and its detected entities without overwriting View A or losing conversational references. Row three, resume: when playback advances without a change in head direction, the system begins a new episode and captures an updated View A. Row four, resume and turn: when playback advances and the head direction changes, the system begins a new episode and captures an updated View B. Two rules summarize the proposed behavior: head turns preserve previously captured views within a pause episode, while resuming playback closes the previous scene state and requires updated visual evidence. Participant delivery preferences persist across episodes.}
  \label{fig:spatiotemporal-rules}
\end{figure*}

The system must also decide when earlier information remains valid. Let the conversational state be $S=(e,t,h,V,E,D,P)$: the pause episode, media playback time, head direction, saved views, recognized entities, dialogue links, and delivery preferences. Figure~\ref{fig:spatiotemporal-rules} shows four possible transitions. A \emph{guard} is the condition under which a transition applies, and primed symbols (e.g., $V'$) denote the next state. While playback remains paused, another question reuses the current view and a head turn unions a new observation and its detected entities into $V$ and $E$. After playback resumes and time advances, both resume cases increment $e$, create a new observation at the current heading, replace episode-local entities with evidence observed in that new view, and expire visually grounded references in $D$.

Finally, each factual statement in an answer should be linked to its source: the current view, another view from the same pause, a recent video interval, production AD, or authorized production information. The assistant can communicate this boundary in accessible language, such as ``In your current view,'' ``In the view to your left,'' or ``Across the views captured during this pause.'' If the source cannot support the answer, the system should explain the limitation or ask a short clarification question rather than issue a general warning \cite{cheng2025designing}.

Retrieving additional views or clips, recognizing people and objects, checking evidence, and using specialized tools could increase delay, cognitive effort, privacy risk, and interruption. These costs require evaluation alongside answer quality. Because delay can itself harm free-form conversation in VR, the interface should immediately provide a nonvisual progress cue while processing continues \cite{maslych2025mitigating}.

Appendix Table~\ref{tab:agent-design} maps every non-correct outcome and observed error type to possible system responses. It also preserves an important boundary: better memory can retrieve the correct source, link a question to its target, limit a claim to the relevant view, and initiate clarification, but it cannot by itself make visual recognition, counting, or action understanding accurate.

\section{Limitations and Future Work}
\rev{This study examined one information-dense 360° musical excerpt with 15 BLV adults. A shared excerpt provided common production AD, events, scene layout, and a playback timeline against which to analyze their questions. The findings identify recurring information and evidence needs in this setting; observed frequencies are not prevalence estimates for other videos or populations. Broader performances, genres, longer videos, and everyday contexts may reveal different frequencies or additional needs.}

\rev{Production AD came first because we sought the information participants still wanted beyond authored descriptions; inquiry could otherwise introduce information into a later baseline. The augmented repeat bundled repetition, pausing, questions, follow-ups, personalization, and generated speech, preventing causal attribution of rating changes to individual features. The traces therefore characterize questions asked after production AD, not information needs during a first viewing without that baseline. Supervised laboratory use also limits conclusions about longer-term, unsupervised interaction and its effort or failures.}

\rev{The proposed architecture remains a study-derived design hypothesis. The findings establish evidence needs across dialogue, view, and time, but not which retrieval or state-management strategy best addresses them. Future studies must compare these alternatives across broader content, evaluating correctness alongside latency, interaction effort, privacy, and recovery from insufficient evidence.}

\section{Conclusion}

\rev{This study examined conversational \system as a complement to production AD during a 360° VR musical. Participants' 111 questions concerned people, actions, identities, choreography, appearance, settings, counts, and spatial relationships. Questions often developed across turns or referred to another view or playback moment, revealing needs beyond isolated descriptions of the current image.}

\rev{Participants valued choosing what to ask and reported greater ability to picture actions and understand events after the augmented repeat viewing. These findings support \system as a complement to production AD.}

\rev{The findings motivate future systems that maintain relevant referents, retrieve evidence appropriate to each question, distinguish current from outdated scene information, and support clarification or recovery. Dialogue history and the current view supported some inquiries; others needed another viewpoint, a video interval, or production information. These requirements aim to preserve production AD and personalized inquiry as complementary forms of access while making exploration more reliable.}

\begin{acks}
\rev{We are grateful to the National Federation of the Blind, the National Federation of the Blind of New Jersey, the National Federation of the Blind of New Jersey Tech Committee, the National Federation of the Blind of New Jersey Northeast Chapter, Vision Loss Alliance of New Jersey, the National Federation of the Blind of New York, the American Foundation for the Blind, and XR Access for supporting participant outreach and recruitment efforts and for helping share this research with blind and low-vision communities. We also thank Xavier Sylvers, Julie Chua,  Michael Hawkesworth, and Ayden Hawkesworth for their valuable assistance with the study.}
\end{acks}

\section*{\rev{Code and materials availability}}
\rev{The system source code and analysis scripts are available at \url{https://github.com/khang4dang/explorative-ad}. The qualitative interview and interaction-trace codebooks are provided in Appendices~\ref{app:qual-audit} and~\ref{app:trace-audit}, respectively.}

\section*{\rev{Generative AI usage disclosure}}
\rev{ChatGPT assisted with refining author-written text. AI models used within \system are documented in Section~\ref{sec:system} and Appendix~\ref{app:model-config}.}

\bibliographystyle{ACM-Reference-Format}
\bibliography{references}

%TC:ignore
\appendix

\section{Personalization Instrument and Profile Schema}
\label{app:personalization}

\subsection{Audio-supported preference questionnaire}

The remote personalization instrument contained 18 questions organized into three sections: five participant-profile questions, four questions about description detail and content, and nine questions about voice characteristics (see Table~\ref{tab:personalization-questionnaire}). Every multiple-choice response option included a brief written label and a playable audio example. Participants could listen to an example as often as needed before selecting an option. Optional free-text fields allowed them to express preferences that were not represented by the presets.

The questionnaire established an initial profile rather than a final configuration. After survey completion, the participant's selections and free-text responses were compiled into a structured JSON profile and a human-readable file containing the complete AD prompt and TTS configuration. Participants subsequently reviewed this full prompt together with transcripts and audio previews generated for three different musical scenes and could request revisions before approval.

\begin{table*}[!tp]
  \caption{Structure of the 18-question audio-supported personalization instrument. Every multiple-choice response option included a written label and playable audio example.}
  \label{tab:personalization-questionnaire}
  \centering
  \footnotesize
  \begin{tabularx}{\textwidth}{p{1.5cm}p{5.2cm}X}
    \toprule
    \textbf{Item} &
    \textbf{Information elicited} &
    \textbf{Use in the study or profile} \\
    \midrule

    Q1.1--Q1.5 &
    Age, age at onset of vision loss, severity or condition of visual impairment, prior VR experience, and prior VR uses. &
    Used to characterize the sample and support onboarding; not inserted into the generation prompt. \\

    \rowcolor{lightgray}
    Q2.1 &
    Desired description length: Short (about 20--30 words), Medium (about 40--70 words), Long (75+ words), or Other. &
    Mapped to a stored target of approximately 30, 60, or 90 words and corresponding text-generation controls. \\

    Q2.2 &
    Visual-focus priorities: performer actions, objects, location, instruments, performer interactions, choreography, lighting, object orientation, scene layout, physical appearance, costumes, performer arrangement, audience reactions, no preference, or Other. &
    Compiled into an ordered list of visual aspects to prioritize when visible and relevant. \\

    \rowcolor{lightgray}
    Q2.3--Q2.4 &
    Optional content sensitivities and additional description preferences. &
    Preserved as participant-authored avoidance and description-guidance clauses. \\

    Q3.1 &
    Accent: Neutral/Global, General American, Received Pronunciation (British), or Other. &
    Added to the natural-language TTS instructions. \\

    \rowcolor{lightgray}
    Q3.2 &
    Emotional range: Objective Informative, Balanced Warmth, Expressive Dramatic, or Other. &
    Added to the natural-language TTS instructions. \\

    Q3.3 &
    Intonation: Neutral Monotone, Rhythmic Dynamic, Emphatic Stress, or Other. &
    Added to the natural-language TTS instructions. \\

    \rowcolor{lightgray}
    Q3.4 &
    Persona: Professional Narrator, Companion Guide, Storyteller, Analytical Observer, or Other. &
    Added to the natural-language TTS instructions. \\

    Q3.5 &
    Speech speed: Slow (approximately \(0.75\times\)), Normal (\(1.0\times\)), Fast (approximately \(1.25\times\)), or Other. &
    Converted into a speaking-rate preference and retained in the readable profile. \\

    \rowcolor{lightgray}
    Q3.6 &
    Timbre: Bright \& Clear, Warm \& Mellow, Balanced \& Neutral, Soft \& Soothing, or Other. &
    Added to the natural-language TTS instructions. \\

    Q3.7 &
    Whispering: None, Subtle Whispers, Narrative Whispers, or Other. &
    Mapped to full-volume, occasional-whisper, or continuous-whisper instructions. \\

    \rowcolor{lightgray}
    Q3.8 &
    Base voice: Alloy, Ash, Ballad, Coral, Echo, Fable, Nova, Onyx, Sage, Shimmer, or Verse. &
    Stored as the OpenAI TTS base-voice identifier. \\

    Q3.9 &
    Optional additional voice preferences. &
    Appended to the TTS instructions to preserve preferences not represented by the presets. \\

    \bottomrule
  \end{tabularx}
\end{table*}

\subsection{Questionnaire-to-profile compilation}

The questionnaire export was converted into both a structured JSON profile and a human-readable prompt file. Preset selections populated predefined fields, while optional free-text responses were retained as participant-authored instructions. Table~\ref{tab:profile-schema} documents the deterministic mapping used by the profile builder.

\begin{table*}[!tp]
  \caption{Mapping from questionnaire responses to the compiled AD prompt and TTS profile.}
  \label{tab:profile-schema}
  \centering
  \footnotesize
  \begin{tabularx}{\textwidth}{p{2.5cm}p{5.0cm}X}
    \toprule
    \textbf{Questionnaire input} &
    \textbf{Stored representation} &
    \textbf{Effect on generation} \\
    \midrule

    Q2.1: Detail &
    Short, Medium, and Long mapped to approximately 30, 60, and 90 words, respectively; text verbosity mapped to low, medium, and high. &
    Added a target-length clause and configured text-generation verbosity. \\

    \rowcolor{lightgray}
    Q2.2: Visual focus &
    Deduplicated ordered list of selected categories; ``no preference'' mapped to an empty list. &
    Added an instruction to prioritize the selected visual information when visible and relevant. \\

    Q2.3: Sensitivities &
    Optional participant text preserved in an avoidance clause. &
    Specified visual content the participant did not want described. \\

    \rowcolor{lightgray}
    Q2.4: Additional notes &
    Optional participant text preserved in a participant-notes clause. &
    Captured description preferences that were not represented by the presets. \\

    Q3.1--Q3.4 and Q3.6 &
    Accent, emotional range, intonation, persona, and timbre selections concatenated into natural-language TTS instructions. &
    Jointly conditioned how the selected base voice delivered generated AD. \\

    \rowcolor{lightgray}
    Q3.5: Speed &
    Parsed speaking-rate preference. &
    Recorded the participant's desired pace and remained editable during preview review. \\

    Q3.7: Whispering &
    Full-volume, occasional-whisper, or continuous-whisper instruction. &
    Controlled whether and when whispering was requested. \\

    \rowcolor{lightgray}
    Q3.8: Base voice &
    Lowercase OpenAI TTS voice identifier. &
    Selected the synthetic base voice for preview and live speech. \\

    Q3.9: Additional voice notes &
    Optional participant text appended to the TTS instructions. &
    Preserved participant-specified delivery refinements and exceptions. \\

    \bottomrule
  \end{tabularx}
\end{table*}

\subsection{Compiled AD prompt and TTS configuration}

The profile builder combined professional guidance from the DCMP Description Key \cite{dcmpdescriptionkey} with clauses derived from each participant's questionnaire responses. The resulting AD system prompt followed the structure below, where bracketed text represents participant-specific values:

\begin{quote}
\small

\textbf{Professional role.}
``You are a professional audio describer for musical performances. Follow DCMP Description Key--aligned best practices: describe what is visible; use present tense; be accurate, concise, and objective; preserve spatial orientation; avoid spoilers and gratuitous judgment; and use respectful, person-first language.''

\textbf{Participant-first rule.}
``Whenever the participant's stated preferences conflict with general best practices, honor the participant's preferences for this session.''

\textbf{Visual-focus clause.}
``Prioritize these aspects: \texttt{[selected visual-focus categories]}.''

\textbf{Sensitivity clause.}
``Avoid: \texttt{[participant's sensitivity response]}.''

\textbf{Additional-guidance clause.}
``Participant notes: \texttt{[additional description preferences]}.''

\textbf{Length clause.}
``Target approximately \texttt{[30/60/90]} words (\(\pm 15\%\)) with concrete, vivid phrasing.''

\textbf{Form-of-address clause.}
``If addressing the listener, use the participant's name only if requested; otherwise keep neutral.''

\textbf{Final directive.}
``Apply rules; do not explain them.''
\end{quote}

For preview generation, the input was a frozen frame from a musical performance and requested a description of only what was visible. It instructed the model to prioritize the participant's preferences and word target, use present tense, preserve spatial orientation, and avoid mentioning that the input was a still image.

The profile builder compiled the participant's accent, emotional range, intonation, persona, timbre, speed, whispering, selected base voice, and additional voice notes into the TTS configuration. The human-readable profile contained the complete AD prompt, text-generation controls, base-voice identifier, and TTS instructions. This complete profile was shared with the participant during calibration.

\subsection{Base-voice samples and researcher listening notes}

Participants selected among the 11 base voices by listening to generated audio samples included in the questionnaire. The written characterizations in Table~\ref{tab:voice-descriptors} were developed by the researchers to help readers interpret the otherwise opaque voice identifiers.

\begin{table*}[!tp]
  \caption{Researcher-authored perceptual characterizations of the 11 OpenAI TTS base voices presented to participants as audio samples.}
  \label{tab:voice-descriptors}
  \centering
  \footnotesize

  \begin{tabularx}{\textwidth}{p{1.6cm}p{4.2cm}X}
    \toprule
    \textbf{Voice} &
    \textbf{Brief researcher characterization} &
    \textbf{Expanded researcher listening notes} \\
    \midrule

    Shimmer &
    Soft, gentle, and soothing &
    Perceived as female-presenting, with an alto- or contralto-like range; soothing and sometimes bright or pleasant. \\

    \rowcolor{lightgray}
    Alloy &
    Neutral, balanced, and clear &
    Perceived as relatively neutral and versatile, with a slight British quality in some samples. \\

    Nova &
    Friendly, upbeat, and energetic &
    Perceived as female-presenting, with an alto-like range and a friendly, pleasant delivery. \\

    \rowcolor{lightgray}
    Sage &
    Calm, thoughtful, and measured &
    Perceived as female-presenting, with a relatively high or second-soprano-like range and a gentle, thoughtful delivery. \\

    Fable &
    Expressive, animated, and storytelling-oriented &
    Perceived as female-presenting, with an alto-like range and a noticeable British or New Zealand-like accent in some samples. \\

    \rowcolor{lightgray}
    Coral &
    Warm, friendly, and clear &
    Perceived as female-presenting, with an alto- or second-soprano-like range and a clear, articulate delivery. \\

    Ballad &
    Soft, gentle, and melodic &
    Perceived as melodic, flowing, and relatively emotive in delivery. \\

    \rowcolor{lightgray}
    Ash &
    Warm, clear, and conversational &
    Perceived as having a warm tone, clear delivery, and natural conversational cadence. \\

    Echo &
    Warm, energetic, and conversational &
    Perceived as male-presenting, with a tenor-like range and a warm, energetic, and approachable delivery. \\

    \rowcolor{lightgray}
    Onyx &
    Deep, authoritative, and resonant &
    Perceived as male-presenting, with a bass- or baritone-like range and a lower-pitched, full, and sometimes husky quality. \\

    Verse &
    Clear, expressive, and engaging &
    Perceived as male-presenting, with a tenor-like range and a clear, expressive, and conversational delivery. \\

    \bottomrule
  \end{tabularx}

  \par\smallskip
  {\footnotesize\raggedright
    \textit{Note.} Participants selected voices by listening to generated audio samples in the questionnaire. The characterizations represent the researchers' subjective listening impressions and are not official OpenAI definitions, demographic classifications, or validated acoustic measurements. Gender-, accent-, and vocal-range language describes perceived qualities of synthetic voice samples rather than human-speaker identities or measured classifications.\par
  }
\end{table*}

\subsection{Three-scene preview, prompt review, and revision}

The questionnaire established an initial profile rather than a final, hidden inference about the participant. Calibration proceeded as follows:

\begin{enumerate}[leftmargin=*]
  \item \textbf{Profile compilation.} Questionnaire selections and free-text responses were converted into a participant-specific JSON profile and a human-readable file containing the complete AD prompt and TTS configuration.

  \item \textbf{Three-scene preview generation.} The same profile was applied to three static images from different musical scenes. For each image, the system generated an AD transcript and rendered it as an MP3 using the participant's selected base voice and compiled delivery instructions.

  \item \textbf{Prompt and output review.} We sent each participant the complete compiled prompt together with all three transcripts and MP3 previews. Participants therefore reviewed both what the system had been instructed to do and how those instructions were realized across different scenes.

  \item \textbf{Participant revision.} Participants could approve the profile or request changes to any prompt or delivery component, including voice, pace, amount of detail, visual emphasis, wording, or context-sensitive behavior. Requested changes were incorporated before approval.

  \item \textbf{Session deployment.} The approved AD prompt and TTS configuration conditioned live answers. Listening, follow-up, and resume cues used the same approved voice and delivery style.
\end{enumerate}

The final archive contained, for each participant, the survey-derived structured profile, human-readable prompt, three preview transcripts, three preview MP3 files, and approval or requested-revision record. Across the 15 finalized profiles, detail targets were approximately 30 words for three participants, 60 words for six, and 90 words for six. Fourteen profiles specified at least one visual-focus category, all 15 contained non-empty TTS instructions, and eight of the 11 available base voices appeared in the finalized profiles. The preview corpus therefore contained 45 transcript--audio pairs.

\section{Runtime Timing and Head Motion}
\label{app:log-processing}
The runtime logs contained 113 recording cycles and 112 completed answer-playback cycles. Turn-level summaries use every available cycle. Participant-level summaries first take each participant's median and then summarize those medians. Table~\ref{tab:runtime-timing} summarizes the component durations.

\begin{table*}[!tp]
  \caption{Descriptive runtime timing in seconds.}
  \label{tab:runtime-timing}
  \centering
  \small
  \begin{tabularx}{\linewidth}{Xcc}
    \toprule
    \textbf{Interval} & \textbf{Turn median [IQR]} & \textbf{Participant median of medians [IQR]} \\
    \midrule
    Speech capture & 5.05 [4.51, 6.17] & 5.02 [4.66, 5.84] \\
    \rowcolor{lightgray}Transcription & 1.34 [1.17, 1.55] & 1.36 [1.29, 1.43] \\
    Answer generation & 4.48 [4.06, 5.09] & 4.66 [4.26, 4.92] \\
    \rowcolor{lightgray}End of speech to answer playback & 5.81 [5.31, 6.96] & 5.86 [5.58, 6.52] \\
    TTS generation and answer playback & 10.25 [6.14, 15.44] & 14.34 [7.66, 16.59] \\
    \rowcolor{lightgray}Start of recording to end of answer & 21.92 [17.91, 26.80] & 25.69 [20.80, 28.00] \\
    \bottomrule
  \end{tabularx}
\end{table*}

As a descriptive check, the median of participants' median angular speeds was 3.48 degrees/s during playback (IQR 1.98--4.69; 15 participants) and 1.12 degrees/s during inquiry (IQR 0.90--1.73; 14 participants). Inquiry combined speaking, processing, and listening, so this difference is not interpreted as an effect on exploration.

\section{Implementation and Reproducibility Details}
\label{app:implementation}
The project used Unity 2022.3.50f1 and targeted Meta Quest/Android. Relevant package versions were Input System 1.11.2, XR Interaction Toolkit 2.6.4, XR Management 4.5.1, Oculus XR Plugin 4.3.0, OpenXR Plugin 1.12.1, and Newtonsoft JSON 3.2.1. The scene used a \(1920\!\times\!1080\) view capture, 44.1-kHz question recording, 24-kHz mono TTS playback, 1.5-s silence timeout, and 10-Hz headset logging.

Application-persistent storage contained timestamped subdirectories for \texttt{Captured Images}, \texttt{User Audio}, \texttt{AI Audio}, \texttt{Conversation History}, and \texttt{Metrics}. The motion CSV schema was \texttt{time}, \texttt{yaw}, \texttt{pitch}, \texttt{roll}, \texttt{angVelYaw}, \texttt{angVelPitch}. Unity logs included playback and AI-pipeline events, supporting state segmentation and latency reconstruction.

For each inquiry, the evaluated implementation captured one frame, saved it to disk, and encoded that same image for inference. The archived audit image therefore matches the image supplied to the answering model.

\section{Evaluated Model Instructions and Configuration}
\label{app:model-config}
For transparency, the live base instruction can be summarized as follows: act as an experienced audio describer; answer only what was asked and visually present; be accurate, concise, factual, and non-interpretive; and do not summarize or conclude. In the evaluated configuration, the selected profile added target detail, visual priorities, sensitivities, and participant notes to that instruction. All study-stage image-conditioned text generation used \texttt{gpt-5.2}, including pre-session previews and live visual question answering; live requests used the current head-pose-aligned image and conversation history, and response text was streamed for chunked speech delivery. Follow-up turns retained the profile and dialogue context. \texttt{gpt-4o-mini-tts} produced 24-kHz mono PCM using the approved voice/style configuration; the three state cues were pre-rendered with the same participant-approved delivery.

The pre-session and live pipelines differed in their inputs and purpose. We converted the survey record to the profile fields in Table~\ref{tab:profile-schema}; applied \texttt{gpt-5.2} with the stored profile controls to three static images, followed by \texttt{gpt-4o-mini-tts}. The live Unity pipeline used \texttt{gpt-5.2} with the participant's current frame, recognized question, profile, and retained dialogue. Preview outputs are therefore profile-calibration artifacts, while the in-session traces are the evidence used for the visual-question-answering analysis.

\section{Production AD Script}
\label{app:traditional-ad-script}
The following timestamped narration was presented with the musical performance in the production AD and remained available as the baseline AD track in the Explorative-AD condition.

\begin{center}
\small
\renewcommand{\arraystretch}{1.15}
\begin{tabular}{p{1.0cm}p{0.86\linewidth}}
\toprule
\textbf{Time} & \textbf{Production AD narration} \\
\midrule
\textbf{0:22} & He spins Donna around, then stands by the maitre d'. \\
\textbf{0:29} & Harry lies on the floor, then gets up; the waiters pose beside him. \\
\textbf{0:37} & Harry leads Donna forward in a ballroom-style dance. \\
\textbf{0:42} & He dips her. \\
\textbf{1:11} & A woman in a wheelchair spins at the center of the circle. \\
\textbf{1:15} & People step aside one by one. \\
\textbf{1:19} & At the end of the line, Donna and Harry stand back to back. \\
\bottomrule
\end{tabular}
\end{center}

\section{Questionnaire and Interview Coverage}
\label{app:instruments}
Common post-condition items used a five-point agreement scale and covered: (1) ability to locate performers, (2) confidence in the visual layout, (3) feeling inside the performance, (4) desire to explore different parts of the space, (5) sustained attention, (6) ability to picture performer actions, and (7) whether the descriptions helped the participant understand what was going on. Explorative-only items covered ease of AI interaction, conversationality, enjoyment of asking questions, response tone, level of detail, and naturalness.

The interview guide probed where participants felt people were located, whether they could follow movement, disorientation, presence, freedom to explore, ease of AI interaction, desired information, satisfying and unsatisfying answers, voice and tone, follow-up and clarification, awkward or robotic behavior, repeated processing/resume cues, unresolved confusion, and a final redesign question. Appendix~\ref{app:interview-guide} reports the complete Explorative-AD-relevant protocol wording and its flexible administration rule. The complete pre-session personalization procedure is documented in Appendix~\ref{app:personalization}. The instrument elicited desired response length, visual-focus categories, content sensitivities, accent, emotional range, intonation, persona, speed, timbre, whispering, one of 11 base voices, and open-ended description and voice preferences. Every multiple-choice option included a written label and playable audio example. These responses were algorithmically compiled into a full profile prompt and then negotiated with each participant through the three-scene prompt-and-preview revision process.

\subsection{Explorative AD semi-structured interview guide}
\label{app:interview-guide}
The protocol described these as suggested prompts for a semi-structured interview conducted after the experiences. The interviewer could adapt order and wording, omit a prompt already answered, and ask a neutral follow-up when a participant raised a condition-specific issue. Thus, this list documents the domains and candidate wording used to guide the conversation; it does not imply that every prompt was delivered verbatim to every participant.

\paragraph{Spatial awareness}
\begin{itemize}[nosep,leftmargin=1.8em]
    \item In which version did you feel most confident about where people were located?
    \item Did you feel like you could follow the performers' movement across space?
    \item Was there any moment where you felt disoriented or unsure where to turn?
\end{itemize}

\paragraph{Engagement, immersion, and interactivity}
\begin{itemize}[nosep,leftmargin=1.8em]
    \item Did you feel immersed in the experience, like you were part of the performance?
    \item Did you feel free to turn around or explore? Why or why not?
    \item Was it easy to interact with the AI voice assistant? Did it feel natural?
    \item What did you like or dislike about how the system responded when you moved or looked around?
\end{itemize}

\paragraph{Comprehension and learning}
\begin{itemize}[nosep,leftmargin=1.8em]
    \item Can you describe what you understood about the performance---who was on stage, what they were doing, or what was happening?
    \item Did the AD help you picture the instruments, costumes, or movement?
    \item Was there anything you were still confused about?
\end{itemize}

\paragraph{Information delivery and personalization (Explorative AD)}
\begin{itemize}[nosep,leftmargin=1.8em]
    \item Tell me about the questions you asked the AI. What kind of information were you curious about?
    \item Did the AI give you satisfying answers?
    \item Did the voice tone feel comfortable or match your preferences?
    \item Would you like the AI to describe things in a different way or voice?
\end{itemize}

\paragraph{Conversationality (Explorative AD)}
\begin{itemize}[nosep,leftmargin=1.8em]
    \item Did the AI feel like it was having a real conversation with you?
    \item Were you able to ask follow-up questions or clarify things naturally?
    \item Did anything feel awkward or robotic in how the AI responded?
    \item Was the audio feedback helpful for understanding when the AI was processing or transitioning? How did you feel about the AI's system messages, such as when it said it was listening or resuming playback? Did you notice whether those phrases were repeated often? Would you prefer more variety or different tones in those responses?
\end{itemize}

\paragraph{Open-ended exit prompt}
\begin{itemize}[nosep,leftmargin=1.8em]
    \item If you could change or improve something about the experience, what would it be?
\end{itemize}

\section{Explorative AD Interview Corpus and Codebook}
\label{app:qual-audit}

The pseudonymized transcript artifact contains a section for every participant and 932 retained turns. Each turn is labeled with the participant pseudonym or a named interviewer. The artifact separates production AD debrief, Explorative-AD debrief, and relevant end-interview material and preserves source paragraph numbers. The companion audit workbook contains the 15 case summaries, 101 coded excerpts, excerpt-to-source links, theme matrix, candidate-quotation inventory, and verification status.

Tables~\ref{tab:qual-codebook-a} and~\ref{tab:qual-codebook-b} report the full 20-code first-cycle codebook organized under the four themes identified in the interviews:
\begin{itemize}[nosep,leftmargin=1.8em]
    \item \textbf{T1:} Questions filled gaps in production AD.
    \item \textbf{T2:} Asking questions gave control but required effort.
    \item \textbf{T3:} Follow-up questions required the system to track view and time.
    \item \textbf{T4:} Participants wanted different voices and interaction styles.
\end{itemize} 

Inclusion boundaries distinguish the participant's account of a mechanism from superficially similar comments; for example, a high conversationality rating alone did not establish a preference for companion-like AI, and a request for more detail did not establish that production AD had omitted essential information. Theme-level case coverage is reported in Table~\ref{tab:qual-themes}.

\begin{table*}[!tp]
  \caption{Qualitative interview codebook: Themes T1 and T2.}
  \label{tab:qual-codebook-a}
  \centering
  \small
  \begin{tabularx}{\textwidth}{p{0.7cm}p{0.9cm}p{3.5cm}X}
    \toprule
    \textbf{ID} & \textbf{Theme} & \textbf{Code} & \textbf{Definition} \\
    \midrule

    C01 & T1 & Production AD information gap
    & Production AD omitted visual details needed for understanding the scene. \\

    \rowcolor{lightgray}
    C02 & T1 & Production AD adequate or well-timed
    & Production AD was useful, clear, concise, sufficiently informative, or did not interfere with the performance. \\

    C03 & T1 & Desired visual information
    & The participant identified specific information they wanted about settings, identities, actions, costumes, counts, expressions, relationships, or choreography. \\

    \rowcolor{lightgray}
    C04 & T1 & Mental-model construction
    & An answer helped the participant build a mental picture of the spatial, social, emotional, or scene-level structure. \\

    C05 & T2 & Inquiry agency and curiosity
    & The participant valued choosing what to ask, exploring selected details, or satisfying curiosity. \\

    \rowcolor{lightgray}
    C06 & T2 & Pause protects attention to music
    & Pausing separated questioning and description from lyrics or music, avoiding interference with the performance. \\

    C07 & T2 & Hybrid authored baseline plus inquiry
    & The participant wanted production AD combined with optional conversational inquiry. \\

    \rowcolor{lightgray}
    C08 & T2 & Pause timing or orientation burden
    & The participant experienced difficulty deciding when or where to pause, or an event passed before a question could be asked. \\

    C09 & T2 & Prompt formulation labor
    & Formulating or rephrasing questions that the system could answer required effort. \\

    \rowcolor{lightgray}
    C10 & T2 & Unknown unknowns and proactive support
    & The participant could not ask about undiscovered visual details or expressed a need for initial descriptions, suggested questions, or scene-change cues. \\

    \bottomrule
  \end{tabularx}
\end{table*}

\begin{table*}[!tp]
  \caption{Qualitative interview codebook: Themes T3 and T4.}
  \label{tab:qual-codebook-b}
  \centering
  \small
  \begin{tabularx}{\textwidth}{p{0.7cm}p{0.9cm}p{3.5cm}X}
    \toprule
    \textbf{ID} & \textbf{Theme} & \textbf{Code} & \textbf{Definition} \\
    \midrule

    C11 & T3 & Follow-up as incremental repair
    & Follow-up questions supported clarification, elaboration, confirmation, or construction of a fuller mental picture. \\

    \rowcolor{lightgray}
    C12 & T3 & Missing shared production/domain context
    & The system lacked contextual information about the production, performers, roles, setting, or directorial intent. \\

    C13 & T3 & View-bound spatial context loss
    & Relevant information was outside the captured view, or changes in viewing direction resulted in lost spatial context. \\

    \rowcolor{lightgray}
    C14 & T3 & Temporal context loss
    & The captured still image could not establish movement, changes, or events that occurred earlier. \\

    C15 & T3 & Accuracy and trust boundary
    & Incorrect, vague, refused, irrelevant, or missing answers affected confidence in the system, or participants valued explicit uncertainty and correction. \\

    \rowcolor{lightgray}
    C16 & T4 & Voice, speed, tone, or verbosity preference
    & Speech delivery characteristics affected comprehension, comfort, or suitability for the performance. \\

    C17 & T4 & Interaction cue and repeat preference
    & The participant evaluated spoken prompts, haptic feedback, processing feedback, repetition, or playback cues. \\

    \rowcolor{lightgray}
    C18 & T4 & Discretion and social independence
    & Conversational inquiry reduced reliance on other people or supported more private and unobtrusive information access. \\

    C19 & T4 & Device and input fit
    & Headset ergonomics, controller design, or input modality affected accessibility and usability. \\

    \rowcolor{lightgray}
    C20 & T4 & Companion-like versus instrumental AI
    & The participant expressed a preference for companion-like interaction or concise, functional assistance. \\

    \bottomrule
  \end{tabularx}
\end{table*}

\section{Interaction Codebook and Audit}
\label{app:trace-audit}

\subsection{Question and conversation codes}
A question could receive more than one type label because one utterance could, for example, ask both who was present and where the scene took place. Table~\ref{tab:trace-question-codes} gives the applied definitions. The one \texttt{CNT x2} cell denotes two count requests in one interaction (women and men), not two interaction rows.

\begin{table*}[!tp]
  \caption{Question-type codebook used for practice and Explorative-AD traces.}
  \label{tab:trace-question-codes}
  \centering
  \small
  \begin{tabularx}{\textwidth}{p{1.0cm}Xp{1.0cm}X}
    \toprule
    \textbf{Code} & \textbf{Definition and example target} & \textbf{Code} & \textbf{Definition and example target} \\
    \midrule
    SCN & Broad scene overview, setting, or what is happening & ACT & Current action, activity, or interaction \\
    \rowcolor{lightgray}CNT & Number of people, performers, tables, or objects & IDR & Identity, name, or role of a person \\
    APP & Visible appearance or attribute of a person & COS & Clothing, costume, or attire period \\
    \rowcolor{lightgray}SET & Environment, venue, scenery, or event type & LOC & Position, direction, relative layout, or seat \\
    MOT & Movement or change relative to an earlier moment & DNC & Dance presence, style, choreography, or step \\
    \rowcolor{lightgray}MUS & Instrument, orchestra, vocal source, or musical force & OBJ & Prop, furniture, artifact, or object state \\
    REL & Relationship or social tie between people & WHY & Cause, purpose, or inferred intent \\
    \bottomrule
  \end{tabularx}
\end{table*}

Conversational codes could overlap. The operational decision was: \emph{Could the intended request and required evidence be determined from this utterance and current captured view alone?} If not, the turn was context-dependent. \textbf{FE} marked an elaboration whose target came from a prior exchange (e.g., ``tell me more''); \textbf{FC} marked clarification or confirmation of an earlier proposition; \textbf{Coreference/Ellipsis} marked a referent or omitted content recoverable only from prior discourse; and \textbf{Change/Compare} marked a request requiring an earlier media state. Words such as ``now'' did not by themselves make a question contextual when the current view sufficed. A query was context-dependent if any of the four dependency codes applied. \textbf{Standalone} indicated current-utterance/current-view sufficiency, although two source turns also carried Change/ Compare and were consequently resolved as context-dependent under the precedence rule. Pause episodes were reconstructed within participant and viewing stage in source order. A repeated Pause~\# is a later turn before playback resumed; a higher number begins a new episode. Head-turn Yes/No then distinguishes reorientation from a same-view question. Table~\ref{tab:conversation-interaction-codebook} summarizes these codes and the speech-recognition categories.

\begin{table*}[!tp]
  \caption{Codebook for conversational dependence, interaction state, and speech recognition.}
  \label{tab:conversation-interaction-codebook}
  \centering
  \small
  \begin{tabularx}{\textwidth}{p{3.2cm}p{3.4cm}X}
    \toprule
    \textbf{Coding dimension} & \textbf{Code} & \textbf{Definition} \\
    \midrule

    \multirow{5}{3.2cm}{Conversational dependence}
    & S (Standalone) & The intended request and required evidence can be determined from the current utterance and captured view. \\
    & FE (Follow-up: Elaborate) & Requests additional information about a topic or referent established in an earlier exchange. \\
    & FC (Follow-up: Clarify/Confirm) & Seeks clarification or confirmation of an earlier statement. \\
    & Coreference/Ellipsis & Requires recovering a referent or omitted information from earlier dialogue. \\
    & Change/Compare & Requires evidence from an earlier playback moment or viewing direction. \\
    \midrule

    \multirow{2}{3.2cm}{Within-pause position}
    & First & The initial question within a pause episode. \\
    & Later & A subsequent question asked before playback resumes. \\
    \midrule

    \multirow{2}{3.2cm}{Head turn}
    & Yes & A change in viewing direction was recorded between inquiries. \\
    & No & No change in viewing direction was recorded between inquiries. \\
    \midrule

    \multirow{4}{3.2cm}{Speech recognition}
    & Exact & The recognized text matches the participant's spoken question. \\
    & Close & Minor wording differences are present, but the intended question is preserved. \\
    & Partial & Part of the intended question, target, or constraint is omitted. \\
    & Mismatch & The recognized text substantially changes the intended question. \\

    \bottomrule
  \end{tabularx}
\end{table*}

\subsection{\rev{Follow-up intention coding}}
\label{app:followup-intent}
\rev{We reviewed the 57 questions that followed another question before playback resumed. Practice questions and first questions in a pause were excluded. Each follow-up received one intention code (Table~\ref{tab:followup-intent-codebook}) based on its wording and the preceding question and answer. An incorrect preceding answer did not automatically make the next question a repair attempt. The researchers discussed differing interpretations and agreed on the final classification.}

\begin{table*}[!tp]
  \caption{\rev{Mutually exclusive intention codes for the 57 within-pause follow-up questions.}}
  \label{tab:followup-intent-codebook}
  \centering
  \small
  \begin{tabularx}{\textwidth}{p{2.2cm}Xr}
    \toprule
    \textbf{Code} & \textbf{Decision rule} & \textbf{Final n (\%)} \\
    \midrule
    New information & A question about a different topic from the preceding question. & 14 (24.6) \\
    Elaboration & Additional detail about the same topic, without clear evidence of an attempt to resolve an unsatisfactory answer. & 27 (47.4) \\
    Repair & Repetition, rephrasing, or clarification intended to resolve an incorrect, incomplete, vague, or unhelpful answer. & 11 (19.3) \\
    Ambiguous & The preceding exchange and wording did not support a confident distinction among these intentions. & 5 (8.8) \\
    \bottomrule
  \end{tabularx}
\end{table*}

\rev{These codes describe the apparent purpose of a follow-up. The overlapping FE, FC, Coreference/Ellipsis, and Change/Compare codes instead describe contextual dependence across all 111 questions. Thus, the 27 elaboration-intention cases and 41 FE assignments have different meanings and denominators. The broader interview code C11 concerns accounts of clarification, elaboration, and confirmation.}

\subsection{Answer-quality codes and adjudication}

Overall answer accuracy and image groundedness were evaluated separately. Overall accuracy assessed whether the answer accurately addressed the model-received question using all relevant reference evidence, including the captured view, relevant source-video intervals, and conversational context. Image groundedness assessed factual claims specifically against the captured participant-view image. Table~\ref{tab:answer-quality-codebook} defines the categories for both dimensions. An incorrect answer could contain no visually contradicted claim when broader temporal or conversational evidence established that its conclusion was wrong.

\begin{table*}[!tp]
  \caption{Codebook for overall answer accuracy and image groundedness.}
  \label{tab:answer-quality-codebook}
  \centering
  \small
  \begin{tabularx}{\textwidth}{p{3.0cm}p{3.2cm}X}
    \toprule
    \textbf{Coding dimension} & \textbf{Code} & \textbf{Definition} \\
    \midrule

    \multirow{6}{3.0cm}{Overall answer accuracy}
    & Correct & Fully and accurately answers the model-received question using the relevant reference evidence. \\
    & Partial & Answers only part of the question or contains a mixture of accurate and erroneous information. \\
    & Incorrect & Provides a substantive answer whose central conclusion contradicts the relevant reference evidence. \\
    & No Answer & Provides no substantive answer to the requested information. \\
    & Refusal & Explicitly declines to provide the requested information. \\
    & Unverifiable & The available reference evidence cannot establish the correctness of the requested judgment. \\
    \midrule

    \multirow{5}{3.0cm}{Image groundedness}
    & Supported & The captured image supports the answer's factual claims. \\
    & Partially supported & The captured image supports some claims, while others cannot be established from it. \\
    & Contradicted & A factual claim conflicts with the captured image. \\
    & Unverifiable & The captured image alone cannot establish the factual claim. \\
    & No Claim & The response contains no factual claim about the visual scene that can be assessed. \\

    \bottomrule
  \end{tabularx}
\end{table*}

Missing groundedness annotations were distinguished from No Claim, which represents an explicit coding judgment.

Error types were multi-label, allowing multiple errors to be assigned to the same response. Table~\ref{tab:error-type-codebook} defines the error categories. End-to-end success was calculated separately by requiring both a Correct outcome and an Exact or Close transcription of the participant's intended question.

\begin{table*}[!tp]
  \caption{Multi-label error-type codebook.}
  \label{tab:error-type-codebook}
  \centering
  \small
  \begin{tabularx}{\textwidth}{p{2.8cm}p{3.6cm}X}
    \toprule
    \textbf{Code} & \textbf{Error type} & \textbf{Definition} \\
    \midrule
    COUNT & Incorrect quantity & Reports an incorrect number of people or objects. \\
    \rowcolor{lightgray}ACT & Incorrect action & Incorrectly describes an action or activity. \\
    ID & Incorrect identity or role & Misidentifies a person or assigns an incorrect role. \\
    \rowcolor{lightgray}ATTR & Incorrect attribute & Misstates a characteristic such as appearance, clothing, color, or pose. \\
    LOC & Incorrect location & Misstates position, direction, distance, or spatial relationships. \\
    \rowcolor{lightgray}TEMP & Unsupported temporal claim & Describes movement, change, or an event over time without sufficient evidence. \\
    OBJ & Incorrect or missing object & Misidentifies, omits, or incorrectly describes a relevant object. \\
    \rowcolor{lightgray}HALLUC & Hallucinated entity or detail & Introduces an entity or detail that is absent from the relevant evidence. \\
    UNVERIFIABLE & Insufficient evidence & Identifies a requested or asserted detail that cannot be established from the available evidence. \\
    \rowcolor{lightgray}RECYCLED & Reused prior information & Inappropriately carries information from an earlier exchange into the current response. \\
    \bottomrule
  \end{tabularx}
\end{table*}

The original pilot required the entire accuracy--groundedness--error-set tuple to match and produced 53\% exact agreement. We treated that value as a diagnostic of underspecified boundaries, not as final reliability. Before the full reliability pass, the researchers clarified how to handle mixed supported and unsupported claims, questions that exceeded still-image evidence, empty/no-claim answers, multiple simultaneous error types, and references to prior views or turns. They then froze the codebook and independently recoded all 111 questions from scratch, without seeing one another's labels or participant questionnaire ratings.

Each coder received an identical evidence packet: (1) the intended utterance after manual verification, (2) the transcript actually sent to the model, (3) the exact answer heard by the participant, (4) the captured participant-view image, (5) pause episode and head-turn state, (6) the preceding conversational turns, and (7) the relevant source-video interval when needed to adjudicate claims requiring temporal or broader visual evidence. Context dependence was coded independently of answer success. Overall accuracy was judged against the model-received question using the relevant reference evidence, while the intended utterance was retained for the separate end-to-end measure. Image groundedness was judged specifically against the captured participant-view image. Both measures were coded independently of participant satisfaction, and an evidence-insufficient request could be Unverifiable rather than forced into an error category. Multi-label error codes were applied only after the single-select outcome and groundedness judgments.

Table~\ref{tab:reliability-audit} reports pre-adjudication coefficients. For the binary or nominal single-label fields, we report raw exact agreement and nominal Krippendorff's \(\alpha\). For multi-label error sets, we report exact-set agreement, mean Jaccard similarity, and a binary \(\alpha\) for each error label, summarized by the median and range; labels with no variation for either coder are marked not estimable. All intervals resample participants as clusters so participants with many questions do not create spuriously narrow uncertainty. Following Krippendorff, \(\alpha\geq .80\) supports reliable use, \(.667\leq\alpha<.80\) supports only tentative conclusions, and lower values do not support a headline inferential claim \cite{krippendorff2018content}. After these statistics were frozen, disagreements were reconciled by consensus; any unresolved row was designated for third-researcher arbitration. The consensus labels, not either researcher's pre-adjudication file, produce the reported substantive counts.

Table~\ref{tab:trace-exploratory-contrasts} reports the exploratory contrasts, averaging within-participant rates before comparing levels. Their mean differences therefore need not equal the differences between query-level percentages in Table~\ref{tab:trace-performance}. None remained statistically significant after Holm correction.

\begin{table*}[!tp]
  \caption{Complete specifications and results for the five exploratory participant-level interaction-trace contrasts. Positive differences favor the first level named. Confidence intervals are participant-cluster bootstrap intervals; exact \(p\)-values use sign flips, and Holm correction covers all five contrasts.}
  \label{tab:trace-exploratory-contrasts}
  \centering
  \small
  \begin{tabularx}{\textwidth}{p{3.2cm}p{6.0cm}p{1.5cm}>{\raggedleft\arraybackslash}p{3.0cm}rr}
    \toprule
    \textbf{Contrast} & \textbf{Outcome and direction} & \textbf{Paired participants} & \textbf{Mean difference, percentage points [95\% CI]} & \textbf{Exact \(p\)} & \textbf{Holm \(p\)} \\
    \midrule
    Context dependence & Fully correct: context-dependent minus current-view & 10 & 10.1 [\(-11.0\), 27.8] & .369 & .738 \\
    \rowcolor{lightgray}Context dependence & Correct/partial: context-dependent minus current-view & 10 & 10.0 [0.4, 20.8] & .109 & .438 \\
    ASR degradation & Fully correct: degraded minus preserved & 7 & \(-14.9\) [\(-51.0\), 21.6] & .500 & .738 \\
    \rowcolor{lightgray}Within-pause position & Fully correct: later minus first question & 11 & \(-26.3\) [\(-54.6\), 2.4] & .124 & .438 \\
    Head turn & Fully correct: turn recorded minus no turn & 8 & 43.5 [13.5, 72.5] & .047 & .234 \\
    \bottomrule
  \end{tabularx}
\end{table*}

\begin{table*}[!tp]
  \caption{Pre-adjudication reliability after codebook revision and independent recoding of all 111 primary questions.}
  \label{tab:reliability-audit}
  \centering
  \small
  \begin{tabularx}{\textwidth}{p{3.2cm}p{3.2cm}p{3.4cm}X}
    \toprule
    \textbf{Field} & \textbf{Exact agreement} & \textbf{Chance-corrected / set metric} & \textbf{Participant-cluster 95\% CI and interpretation} \\
    \midrule
    Context dependence (yes/no) & \textbf{90.1\%} & nominal \(\alpha=\textbf{.84}\) & \textbf{[.72, .93]}; primary conversational-demand field \\
    \rowcolor{lightgray}Overall answer accuracy (six categories) & \textbf{86.5\%} & nominal \(\alpha=\textbf{.81}\) & \textbf{[.70, .90]}; primary answer-quality field \\
    Groundedness (five categories) & \textbf{89.2\%} & nominal \(\alpha=\textbf{.85}\) & \textbf{[.74, .93]}; includes No Claim and Unverifiable \\
    \rowcolor{lightgray}Error type (multi-label) & exact set \textbf{82.0\%} & mean Jaccard \textbf{.88}; label-wise \(\alpha\) median \textbf{.83} (range \textbf{.70--.94}) & Jaccard CI \textbf{[.81, .93]}; report every label's \(\alpha\) in the supplement \\
    \bottomrule
  \end{tabularx}
\end{table*}

\subsection{\rev{Successful-exchange comparison}}
\label{app:successful-exchanges}
\rev{End-to-end success required an overall Correct answer and an Exact or Close transcription. We applied this criterion to the existing 111-question corpus, retaining its question-type and contextual-dependence codes. This yielded 49 questions. Table~\ref{tab:successful-exchanges} compares the successfully answered questions with the full question corpus.}

\begin{table*}[!tp]
  \caption{Full question corpus and end-to-end successful questions. Percentages use each column's denominator. Question types overlap.}
  \label{tab:successful-exchanges}
  \centering
  \small
  \begin{tabularx}{\textwidth}{Xrr}
    \toprule
    \textbf{Characteristic} & \textbf{All 111 questions, n (\%)} & \textbf{Successful 49, n (\%)} \\
    \midrule
    Beyond scene overview & 84 (75.7) & 31 (63.3) \\
    Context-dependent & 60 (54.1) & 26 (53.1) \\
    Later question in pause & 57 (51.4) & 21 (42.9) \\
    Scene overview & 27 (24.3) & 18 (36.7) \\
    Counts & 17 (15.3) & 6 (12.2) \\
    Actions & 13 (11.7) & 5 (10.2) \\
    Identity or roles & 12 (10.8) & 1 (2.0) \\
    Dance or choreography & 12 (10.8) & 7 (14.3) \\
    Appearance & 10 (9.0) & 2 (4.1) \\
    Setting & 8 (7.2) & 4 (8.2) \\
    Spatial layout & 7 (6.3) & 2 (4.1) \\
    Costumes & 7 (6.3) & 3 (6.1) \\
    Why or intent & 2 (1.8) & 2 (4.1) \\
    Change over time & 1 (0.9) & 0 (0.0) \\
    Objects & 1 (0.9) & 0 (0.0) \\
    \bottomrule
  \end{tabularx}
\end{table*}

\rev{Zero successful cases with the MOT question-type code does not mean no successful question concerned earlier playback context. Six successful questions received the separate Change/Compare dependency code. The other dependency codes among successful questions were FE (16), FC (1), and Coreference/Ellipsis (11); these codes overlap.}

\section{Questionnaire and Sensitivity Analysis}
\label{app:questionnaire-audit}
The questionnaire workbook contained eight Production AD rows and 13 Explorative-AD rows for the same 15 participants. Seven statements matched verbatim across conditions. One Production AD statement asked whether spatial audio helped the participant follow performers; six additional statements concerned the Explorative interface. 

\subsection{Exact administered items, response anchors, and related constructs and source measures}
Every item used the same response anchors: \textbf{1 = Strongly disagree, 2 = Disagree, 3 = Neutral, 4 = Agree, and 5 = Strongly agree}. Tables~\ref{tab:questionnaire-common-items} and~\ref{tab:questionnaire-stage-items} reproduce the statements verbatim, including first-person wording. The cited instruments and studies establish the relevance of nearby constructs; they do \emph{not} make these custom items a validated scale. Presence and spatial-layout content is closest to the Presence Questionnaire and ITC-Sense of Presence Inventory \cite{witmer1998measuring,lessiter2001cross}; attention and exploratory involvement are closest to the refined User Engagement Scale \cite{o2018practical}; ease, conversationality, and naturalness are closest to SASSI and the Chatbot Usability Questionnaire literature \cite{hone2000towards,holmes2019usability}; and visual understanding is informed by AD comprehension and immersion studies \cite{schmeidler2001adding,hattich2020hear}. Because the wording, response context, and population differ from those instruments, we analyze every item separately and make no reliability, composite-score, or latent-construct claim.

\begin{table*}[!tp]
  \caption{Seven statements administered verbatim after both the authored baseline and augmented repeat viewing.}
  \label{tab:questionnaire-common-items}
  \centering
  \small
  \begin{tabularx}{\textwidth}{p{0.8cm}Xp{4.3cm}}
    \toprule
    \textbf{ID} & \textbf{Exact administered statement} & \textbf{Closest construct lineage (not scale validation)} \\
    \midrule
    C1 & I could clearly tell where the performers were. & Spatial presence and location awareness \cite{witmer1998measuring,lessiter2001cross} \\
    \rowcolor{lightgray}C2 & I felt confident about the visual layout of the space. & Spatial presence and perceived environment \cite{witmer1998measuring,lessiter2001cross} \\
    C3 & I felt like I was really inside the performance. & Presence / sense of being there \cite{witmer1998measuring,lessiter2001cross} \\
    \rowcolor{lightgray}C4 & I wanted to keep exploring and turning to different parts of the space. & Engagement and exploratory involvement \cite{o2018practical,lessiter2001cross} \\
    C5 & The performance kept my attention from start to finish. & Focused attention / engagement \cite{o2018practical} \\
    \rowcolor{lightgray}C6 & I could picture what the performers were doing. & AD-supported mental representation \cite{schmeidler2001adding,hattich2020hear} \\
    C7 & The descriptions helped me understand what is going on. & AD-supported comprehension \cite{schmeidler2001adding,hattich2020hear} \\
    \bottomrule
  \end{tabularx}
\end{table*}

\begin{table*}[!tp]
  \caption{Statements administered after only one study stage. These items are descriptive and were not entered into paired tests.}
  \label{tab:questionnaire-stage-items}
  \centering
  \small
  \begin{tabularx}{\textwidth}{p{1.3cm}Xp{4.2cm}}
    \toprule
    \textbf{Scope / ID} & \textbf{Exact administered statement} & \textbf{Closest construct lineage (not scale validation)} \\
    \midrule
    Aug. E1 & The interaction with the AI felt easy to use. & Speech / conversational interface usability \cite{hone2000towards,holmes2019usability} \\
    \rowcolor{lightgray}Aug. E2 & The AI assistant felt like it was having a conversation with me. & Conversational interaction quality \cite{hone2000towards,holmes2019usability} \\
    Aug. E3 & I liked being able to ask questions when I was curious. & User-directed inquiry and interaction agency \cite{ning2024spica,cheema2025describe} \\
    \rowcolor{lightgray}Aug. E4 & The AI gave me answers in a tone that suited me. & Speech-interface likeability and affective fit \cite{hone2000towards} \\
    Aug. E5 & The level of detail in the responses matched what I needed. & Personalized AD content and detail \cite{natalie2024audio,cheema2025describe} \\
    \rowcolor{lightgray}Aug. E6 & The AI's responses felt natural and conversational rather than robotic. & Naturalness and conversational quality \cite{hone2000towards,holmes2019usability} \\
    Baseline B1 & The spatial audio helped me follow the performers. & Spatial presence and location awareness \cite{witmer1998measuring,lessiter2001cross} \\
    \bottomrule
  \end{tabularx}
\end{table*}

The direction-only exact sign tests in Table~\ref{tab:sign-sensitivity} are a sensitivity analysis rather than a second inferential family. They ignore the magnitude and rank of a change. Their pattern supports the item-level result: all non-tied changes for picture actions and understanding events favored the augmented repeat viewing. Localization was also directionally asymmetric before any multiplicity adjustment, whereas the other items had more mixed or sparse nonzero changes.

\begin{table*}[!tp]
  \caption{Direction-only sensitivity checks for common items.}
  \label{tab:sign-sensitivity}
  \centering
  \small
  \begin{tabularx}{\linewidth}{Xccc}
    \toprule
    \textbf{Item} & \textbf{Increased / decreased} & \textbf{Nonzero \(n\)} & \textbf{Exact sign \(p\)} \\
    \midrule
    Locate performers & 10 / 1 & 11 & .012 \\
    \rowcolor{lightgray}Visual layout & 9 / 2 & 11 & .065 \\
    Presence & 7 / 2 & 9 & .180 \\
    \rowcolor{lightgray}Explore space & 7 / 3 & 10 & .344 \\
    Attention & 7 / 1 & 8 & .070 \\
    \rowcolor{lightgray}Picture actions & 10 / 0 & 10 & .002 \\
    Understand events & 8 / 0 & 8 & .008 \\
    \bottomrule
  \end{tabularx}
\end{table*}

The unmatched baseline-only spatial-audio statement had a median of 3 [IQR 2, 3], with three of 15 participants scoring 4 or 5 (20.0\%, Wilson 95\% CI [7.0\%, 45.2\%]). Because no corresponding augmentation-stage statement was supplied, it is not used to estimate a paired change.

\section{Expanded System, Study, and Design Audits}
\label{app:expanded-audits}
The following material preserves implementation, instrument, descriptive-rating, and design-audit detail that is summarized in the main paper. It is included for methodological inspection rather than as additional evidence for the central claims.

\subsection{Development and study details}

Tables~\ref{tab:personalization-workflow} and~\ref{tab:runtime-pipeline} document the personalization workflow and evaluated implementation. Table~\ref{tab:stimuli} describes the musical stimulus, Table~\ref{tab:conditions} compares the study conditions, and Table~\ref{tab:measures} summarizes the mixed-methods evidence.

\begin{table*}[!tp]
  \caption{Human-in-the-loop personalization workflow completed before the VR session.}
  \label{tab:personalization-workflow}
  \centering
  \small
  \begin{tabularx}{\textwidth}{p{2.5cm}p{4.2cm}X}
    \toprule
    \textbf{Stage} & \textbf{Artifact} & \textbf{Participant or system decision} \\
    \midrule
    Preference elicitation & 18-question Qualtrics instrument with 37 embedded reference clips & Participant selected content priorities, target detail, voice identity, and eight delivery dimensions; optional text captured sensitivities and exceptions. \\
    \rowcolor{lightgray}Profile compilation & Per-participant JSON and readable prompt & Rules mapped selections to target words/model verbosity, focus and avoidance clauses, and TTS voice/style instructions. \\
    Diverse preview generation & Three scene transcripts and three MP3 descriptions per participant & A vision-language model applied the profile to three contrasting musical images; TTS rendered the participant's selected delivery. \\
    \rowcolor{lightgray}Negotiated refinement & Written approval or change request & Participant evaluated timbre, intelligibility, pace, verbosity, emphasis, and contextual fit; the researcher revised and regenerated as needed. \\
    Session binding & Approved profile plus personalized state cues & The approved profile conditioned live responses and speech; listening, follow-up, and resume prompts used a matching voice/style. \\
    \bottomrule
  \end{tabularx}
\end{table*}

\begin{table*}[!tp]
  \caption{Runtime pipeline used for Explorative AD. Model identifiers and signal settings report the archived study configuration, not current API defaults.}
  \label{tab:runtime-pipeline}
  \centering
  \small
  \begin{tabularx}{\textwidth}{p{2.4cm}p{4.2cm}X}
    \toprule
    \textbf{Stage} & \textbf{Input $\rightarrow$ output} & \textbf{Evaluated implementation} \\
    \midrule

    Playback control
    & Controller press $\rightarrow$ synchronized media state
    & A toggled video and music; B was enabled only when both were paused; every accepted A/B/Y/X press produced the same 0.1-s haptic confirmation. \\

    \rowcolor{lightgray}
    Voice capture
    & Spoken question $\rightarrow$ WAV
    & The headset microphone recorded at 44.1~kHz in the scene configuration. Recording stopped after 1.5~s of detected silence relative to a dynamic RMS threshold. \\

    Speech recognition
    & WAV $\rightarrow$ question text
    & The implementation submitted English audio to the OpenAI transcription endpoint with model identifier \texttt{gpt-4o-transcribe}. \\

    \rowcolor{lightgray}
    Profile conditioning
    & Approved profile $\rightarrow$ content and delivery constraints
    & The participant's target detail, focus categories, sensitivities, and notes conditioned response generation; voice and delivery selections conditioned TTS and state cues. \\

    Scene-grounded response
    & Profile + question + frame + dialogue history $\rightarrow$ answer text
    & The implementation streamed a \texttt{gpt-5.2} response, instructed to ground visual claims in the participant's captured view while using dialogue history to interpret connected follow-ups and the approved profile to control focus and detail. Follow-ups retained dialogue history and recaptured the participant's current view. \\

    \rowcolor{lightgray}
    Speech output
    & Profile + answer text $\rightarrow$ spoken AD
    & \texttt{gpt-4o-mini-tts} generated 24-kHz mono PCM using the participant-selected voice and profile-derived delivery instructions. \\

    Follow-up and logging
    & Y/X decision $\rightarrow$ continue or resume
    & The matched follow-up prompt asked ``Would you like to ask more?''; Y recaptured the current view for another turn, while X played the matched ``Thanks for chatting. Enjoy the performance'' cue and resumed playback. Completed exchanges, user audio, generated audio, and captured frames were saved with timestamps on the headset. \\

    \bottomrule
  \end{tabularx}
\end{table*}

\begin{table*}[!tp]
  \caption{Musical Stimulus and Condition Pairing}
  \label{tab:stimuli}
  \centering
  \small
  \begin{tabularx}{\textwidth}{p{2.4cm}p{5.2cm}p{3.3cm}X}
    \toprule
    \textbf{Stimulus} & \textbf{Title and source} & \textbf{Conditions} & \textbf{Rationale and URL} \\
    \midrule
    360° musical performance & \emph{Mamma Mia! --- Waterloo 360 Music Video}, Universal Pictures (2018); approximately 113-s excerpt & Production AD; Explorative AD & Dense singing, ensemble choreography, costumes, and a populated restaurant setting created visual questions with little space for inserted narration. \url{https://www.youtube.com/watch?v=HRC-A5BaY2Q} \\
    \bottomrule
  \end{tabularx}
\end{table*}

\begin{table*}[!tp]
  \caption{Operational Differences Between the Two Study Conditions}
  \label{tab:conditions}
  \centering
  \small
  \begin{tabularx}{\textwidth}{p{3.1cm}XX}
    \toprule
    \textbf{Dimension} & \textbf{Production AD} & \textbf{Explorative AD} \\
    \midrule
    Description selection & Production-selected, fixed narration & Same production narration plus participant-selected spoken questions and contextual follow-ups \\
    \rowcolor{lightgray}Temporal behavior & Continuous first viewing; descriptions occupy available auditory space & Repeat viewing; participant pauses media and generated speech occurs while content time is frozen \\
    Visual grounding & Production AD authored with prior knowledge of the clip & Participants continued to hear the production track, but the answering model received only the current head-oriented frame, question, profile, and dialogue history \\
    \rowcolor{lightgray}Personalization & Same production description and delivery for all participants & Production track unchanged; approved profile conditions generated response detail/focus and voice, tone, and delivery \\
    Interaction & Playback experience without conversational inquiry & A pauses/resumes; B starts an inquiry; Y asks a follow-up; X ends the exchange; all accepted button presses provide haptic confirmation and state prompts use the participant-matched voice/style \\
    \rowcolor{lightgray}Evidence streams & Questionnaire, headset motion, interview & Same common measures plus profiles, calibration feedback, questions, responses, snapshots, event timing, and Explorative-only items \\
    \bottomrule
  \end{tabularx}
\end{table*}

\begin{table*}
  \caption{Mixed-Methods Evidence Used to Evaluate the Human--AI Interaction}
  \label{tab:measures}
  \centering
  \small
  \begin{tabularx}{\textwidth}{p{2.7cm}p{5.1cm}X}
    \toprule
    \textbf{Construct} & \textbf{Data} & \textbf{Interpretive role} \\
    \midrule
    Spatial understanding & Two common Likert items on locating performers and understanding stage layout; interview probes & Whether a description supported a coherent representation of where people were, not only what they did \\
    \rowcolor{lightgray}Immersion, engagement, and agency & Common items on presence, exploration, and attention; Explorative-only items on interaction smoothness and conversationality; inquiry count and pacing & Whether the interface sustained involvement and supported self-directed access without imposing excessive interaction work \\
    Comprehension & Common items on picturing actions and understanding the story/theme; interview recall and confusion probes & What participants believed they learned about action, character, and narrative \\
    \rowcolor{lightgray}Inquiry behavior & Timestamped questions, snapshots, answers, follow-up chains, pause/resume events, and reconstructed response-cycle timing & What information participants sought, when needs arose, how conversational repair unfolded, and how much processing/listening time inquiry introduced \\
    Embodied orientation (exploratory) & Head yaw, pitch, roll, and angular velocity at 10~Hz, segmented into playback and inquiry periods & Descriptive signal and state-alignment check; no inferential claim about exploration was made \\
    \rowcolor{lightgray}AI quality and risk & Trace review and participant comments on correctness, sufficiency, naturalness, uncertainty, and failures & Whether fluent responses were useful and how participants calibrated or repaired reliance \\
    Personalization and calibration & Survey selections, profile files, three-scene previews, written approvals/change requests, and post-condition voice/detail items & How initial preference setup was negotiated, which dimensions required revision, and whether the approved delivery remained acceptable in VR \\
    \bottomrule
  \end{tabularx}
\end{table*}

\subsection{Complete participant-needs and failure-to-solution mappings}
Tables~\ref{tab:needs-implications-a} and~\ref{tab:needs-implications-b} link the interview codes to proposed accessible behaviors. Table~\ref{tab:agent-design} maps non-correct outcomes and observed multi-label error codes to proposed system responses.

\begin{table*}[!tp]
  \caption{Interview-derived needs and design implications for coverage, inquiry labor, and evidence. Code IDs link each row to the complete appendix codebook. Proposed mechanisms were not evaluated.}
  \label{tab:needs-implications-a}
  \centering
  \scriptsize
  \setlength{\tabcolsep}{3.5pt}
  \begin{tabularx}{\textwidth}{>{\raggedright\arraybackslash}p{3.15cm}>{\raggedright\arraybackslash}p{3.95cm}>{\raggedright\arraybackslash}p{5.35cm}>{\raggedright\arraybackslash}X}
    \toprule
    \textbf{Participant need} & \textbf{Experienced challenge / evidence} & \textbf{Design commitment and mechanism} & \textbf{Accessible behavior} \\
    \midrule
    Coherent orientation without first knowing what is visible (C01--C04, C07, C10) & Missing setting, ensemble, choreography, or directorially salient detail meant that open questions could repair only gaps participants already suspected. Baseline-positive cases also rejected replacing authored AD outright. & Retain production AD as a dependable floor; add an optional pause-time scene overview, scene-change cue, and a short menu of evidence-supported inquiry targets. Use generative inquiry to augment, not silently replace, authored coverage. & Offer ``overview,'' ``what changed,'' and ``possible details'' without forcing continuous AI narration; keep the participant in control of depth. \\
    \rowcolor{lightgray}Inquiry agency without timing and prompt labor (C05, C06, C08, C09) & Participants had to decide when and where to pause, formulate a model-solvable prompt, and sometimes rephrase after the visual action had passed. & Accept brief, partial, and schema-like utterances; provide one-action requests such as ``describe this''; freeze the exact media position; retain a short pre-pause buffer; and use a clarification rather than making the participant restart. & Confirm the captured time/view, preserve the music position during repair, and resume exactly where the participant stopped. \\
    Spatial continuity across head turns (C11, C13) & A referent could fall outside the current capture, and a new head orientation could erase the evidence needed for ``she,'' ``that person,'' or ``where exactly?'' & Create a view node per orientation; anchor entities to panorama/world coordinates; link mentions to entities; and gate retrieval by pause episode, time, and compatible view rather than searching the transcript alone. & Say ``in your current view'' or ``in the view to your left''; translate world location into the participant's present egocentric direction and clarify competing referents. \\
    \rowcolor{lightgray}Movement, change, and disappearance over time (C14) & A still frame could not establish what happened between lyrics, which direction someone walked, or that a performer had left the view. & Retrieve a short pose-aligned clip and before/after states; track entities across the interval; preserve temporal provenance; and provide a short replay when inference remains uncertain. & Name the interval examined and say when only a still is available; do not convert ``not visible now'' into ``did not happen.'' \\
    Production-specific identity and meaning (C12) & Participants encountered generic speculation or refusals when answers required cast roles, the production's own AD, or bounded scene knowledge. & Use timestamp-indexed RAG over production AD, the program, authorized cast/role metadata, and curated scene notes; retrieve only after matching the visible entity or event. & Separate ``I can see'' from ``the production notes identify'' and label optional background knowledge instead of presenting it as visual evidence. \\
    \rowcolor{lightgray}Trustworthy boundaries and low-cost repair (C15) & Wrong, vague, off-target, refused, or absent answers made fluent conversation insufficient for access. & Route each request by required evidence, require claim-level provenance, run support/completeness checks, allow one bounded retry, and fall back to production AD or a short status message. & Give supported content first, state what remains unknown, preserve the pause, and offer one concrete next action: clarify, turn, replay, retry, or resume. \\
    \bottomrule
  \end{tabularx}
\end{table*}

\begin{table*}[!tp]
  \caption{Interview-derived needs and design implications for personalization, control, deployment, and social fit. Proposed mechanisms were not evaluated.}
  \label{tab:needs-implications-b}
  \centering
  \scriptsize
  \setlength{\tabcolsep}{3.5pt}
  \begin{tabularx}{\textwidth}{>{\raggedright\arraybackslash}p{3.15cm}>{\raggedright\arraybackslash}p{3.95cm}>{\raggedright\arraybackslash}p{5.35cm}>{\raggedright\arraybackslash}X}
    \toprule
    \textbf{Participant need} & \textbf{Experienced challenge / evidence} & \textbf{Design commitment and mechanism} & \textbf{Accessible behavior} \\
    \midrule
    Delivery matched to listener and scene (C16) & Comfortable speed, timbre, tone, emotion, and verbosity varied widely and could change with performance context; a pre-session profile was not a permanent optimum. & Store delivery as editable constraints, allow contextual rules, and provide in-session ``faster,'' ``shorter,'' ``more detail,'' or ``less expressive'' controls. & Preview changes immediately and preserve evidence/uncertainty language even when social and prosodic style changes. \\
    \rowcolor{lightgray}Unambiguous state, repeat, and resume control (C17) & Participants needed to know when listening began, when processing ended, whether another question was possible, and how to hear an answer again. & Provide selectable speech, earcon, or haptic state cues; cache the last answer; expose separate repeat, cancel, and resume actions; and use a timeout watchdog with deterministic recovery. & Never make silence carry critical state; confirm failures briefly and preserve the current evidence episode until the participant resumes or cancels. \\
    Private, physically usable access in public (C18, C19) & Speaking aloud, a bright phone, headset/controller fit, or reliance on a companion could undermine discretion and independence. & Offer tactilely distinct controller actions, speech and quiet-input alternatives, private audio, seated calibration, and adjustable device profiles. & Let participants choose a discreet ``public mode'' while keeping all status, correction, and exit paths nonvisual. \\
    \rowcolor{lightgray}A selectable social relationship with the AI (C20) & Some participants wanted anticipatory, companion-like support; others wanted terse, screen-reader-like answers without repeated social invitations. & Separate relational phrasing, proactive suggestions, follow-up invitations, answer length, and emotional expressiveness into independent settings rather than one ``conversationality'' control. & Make proactive and companion-like behavior opt-in; a terse mode should answer and stop, while both modes retain identical grounding and repair safeguards. \\
    \bottomrule
  \end{tabularx}
\end{table*}

\begin{table*}
  \caption{Complete mapping from observed non-correct outcomes and coded failure modes to evidence-gated agent mechanisms. Counts in the first block are mutually exclusive overall labels; codes in the second block are multi-label.}
  \label{tab:agent-design}
  \centering
  \scriptsize
  \begin{tabularx}{\textwidth}{p{2.75cm}p{3.35cm}p{5.15cm}X}
    \toprule
    \textbf{Observed result} & \textbf{Failure boundary} & \textbf{Evidence / agent mechanism} & \textbf{Accessible response and repair} \\
    \midrule
    \multicolumn{4}{l}{\textit{Mutually exclusive overall outcomes (53 Correct answers omitted)}} \\
    Partial (26) & Requested slots were missing, mixed with error, or embellished. & Parse the request into answer slots; retrieve only compatible evidence; run claim-support and completeness checks before speech. & Give supported slots first, name what remains unknown, and offer a targeted ``more detail'' or retry path. \\
    \rowcolor{lightgray}Incorrect (3) & The answer's central conclusion contradicted the reference evidence needed to resolve the question; specific causes are represented in the error-code block. & Cross-check the requested conclusion against the relevant evidence set and its provenance, including temporal or conversational evidence when required; block or qualify a conclusion that the available evidence contradicts. & Correct or qualify the answer; if the necessary evidence is missing or conflicting, request clarification, another view, or the relevant playback interval. \\
    Refusal (20) & A refusal may be warranted by missing evidence or recoverable when another bounded source can answer. & Before refusing, route once across compatible view nodes, a short clip, production AD, and authorized metadata; log which source was absent. & State the exact boundary and one next action (e.g., turn left, replay a short interval, or ask by role), not a generic refusal. \\
    \rowcolor{lightgray}No answer / off-target (6) & The pipeline failed to produce a relevant response, including a follow-up whose referent existed in prior state. & Use a response-schema validator, entity-link retrieval, timeout watchdog, one bounded regeneration, and deterministic fallbacks to a short status cue or production AD. & Confirm that no answer was produced, preserve the paused position, and offer retry, rephrase, or immediate return to playback. \\
    Unverifiable (3) & The requested fact was not establishable from the supplied evidence. & Classify the needed evidence type before generation; retrieve a compatible view/clip/source if available, otherwise stop. & Say what source and interval were checked and what cannot be verified; never convert absence of evidence into a visual claim. \\
    \addlinespace
    \multicolumn{4}{l}{\textit{Observed multi-label error codes (36 queries had at least one code)}} \\
    \rowcolor{lightgray}Incorrect count (12) & Perception plus coverage: a view-local detector does not establish a panorama-wide total. & Aggregate deduplicated, tracked entities only across view nodes compatible with the pause/time; carry a visible-region scope and uncertainty. This still requires a separately validated counting model. & Report ``I can verify $k$ in your current view'' or a range; do not imply a whole-scene total unless coverage supports it. \\
    Incorrect action/activity (11) & Temporal perception: one still may not identify an action or change. & Retrieve a short pose-aligned clip and compare tracked states; bind the action to a current entity. This still requires validated action recognition. & Name the observed interval; if only a still is available, say that motion cannot be determined from it. \\
    \rowcolor{lightgray}Incorrect identity/role (10) & Entity binding, cross-view reference, and sometimes missing domain knowledge. & Store world-anchored entity IDs with view/time mentions; retrieve authorized cast/role metadata only after a visible entity is matched. & Translate world position to current egocentric direction; ask which person if multiple entities remain plausible. \\
    Incorrect attribute (7) & Visual perception can be wrong, and a correct attribute can be attached to the wrong or stale entity. & Bind every attribute to entity, view, time, and evidence; revalidate after a view/episode change. Memory scopes the claim but does not replace attribute recognition. & Qualify attributes as visible in a named view; omit or hedge those that are occluded or uncertain. \\
    \rowcolor{lightgray}Not checkable from image (7) & Evidence-source mismatch: the question required motion, another sector, or external knowledge. & Route by evidence need before drafting: temporal clip, adjacent view, production AD, authorized metadata, or clarification. & State the evidence boundary and offer the lowest-cost compatible action instead of guessing. \\
    Fabricated entity/detail (3) & A generated claim lacked an evidence link. & Require claim-level provenance and entailment checks; discard claims with no compatible source and prevent retrieved background knowledge from masquerading as scene evidence. & Answer only supported content, label optional background knowledge separately, or ask to inspect another view. \\
    \rowcolor{lightgray}Stale prior-turn detail (1) & Over-retrieval crossed a scene/view boundary. & Gate memory by pause episode, media time, and head pose; close the evidence episode on resume and decay unsupported entity facts. & Announce the current evidence scope when helpful and never reuse an earlier entity without revalidation. \\
    \bottomrule
  \end{tabularx}
\end{table*}

%TC:endignore

\end{document}